%% file: main.tex
\pdfoutput=1
\documentclass[12pt,letterpaper]{article}
\usepackage[margin=1.09in,headheight=15pt,footskip=30pt]{geometry}
\usepackage[T1]{fontenc}
\usepackage[utf8]{inputenc}
\usepackage{libertinus}
\usepackage{amsmath}
\usepackage{libertinust1math}
\usepackage{microtype,booktabs,array,caption,tikz,placeins,etoolbox}
\usetikzlibrary{shapes.geometric}
\usepackage[round,authoryear]{natbib}
\usepackage{titlesec}
\definecolor{navy}{HTML}{234E6B}
\newcommand{\wptitle}{World Model Econometrics: With an Application to Yield Curve Pricing}
\usepackage[colorlinks=true,linkcolor=navy,citecolor=navy,urlcolor=navy,
 pdftitle={\wptitle}]{hyperref}
\titleformat{\section}{\Large\bfseries}{\thesection}{.65em}{}
\titleformat{\subsection}{\large\bfseries}{\thesubsection}{.65em}{}
\titleformat{\paragraph}[runin]{\normalfont\normalsize\bfseries}{\theparagraph}{0pt}{}
\titlespacing*{\section}{0pt}{2.2ex plus .6ex}{1.2ex}
\titlespacing*{\subsection}{0pt}{1.8ex plus .4ex}{.9ex}
\titlespacing*{\paragraph}{0pt}{0pt}{1em}
\newcommand{\exhibitsize}{\linespread{1.04}\footnotesize}
\DeclareCaptionFont{exhibit}{\exhibitsize}
\DeclareCaptionLabelSeparator{exhibit}{.\enspace}
\newcommand{\chosen}{\hat{\xi}}
\newcommand{\approxloss}{\tilde{J}}
\newcommand{\notes}[1]{\par\vspace{7pt}\noindent\begin{minipage}{\linewidth}%
  \exhibitsize\textit{Notes.}\enspace #1\end{minipage}}
\ExplSyntaxOn
\tl_new:N \l_wm_table_tl
\tl_new:N \l_wm_header_tl
\cs_new_protected:Npn \wmTableInput #1
  {
    \file_get:nnN {tables/#1.tex} {} \l_wm_table_tl
    \tl_replace_all:Nnn \l_wm_table_tl { Gaussian ~ AR(1) } { One ~ law }
    \tl_replace_all:Nnn \l_wm_table_tl { Gaussian } { One ~ law }
    \tl_replace_all:Nnn \l_wm_table_tl { Two-law } { Two ~ laws }
    \tl_replace_all:Nnn \l_wm_table_tl { Direct ~ inference } { Numerical ~ integration }
    \tl_replace_all:Nnn \l_wm_table_tl { & ~ - } { & \ensuremath{-} }
    \tl_replace_all:Nnn \l_wm_table_tl { & ~ + } { & \ensuremath{+} }
    \exp_after:wN \wm_table_header:w \l_wm_table_tl
  }
\cs_new_protected:Npn \wm_table_header:w #1 \toprule #2 \\
  {
    \tl_set:Nn \l_wm_header_tl {#2}
    \tl_replace_all:Nnn \l_wm_header_tl { & } { & \bfseries }
    #1 \toprule \bfseries \tl_use:N \l_wm_header_tl \\
  }
\ExplSyntaxOff
\newcommand{\tabresult}[4]{\begin{table}[!htbp]\raggedright
  \exhibitsize\caption{#2}\label{tab:#1}%
  \renewcommand{\arraystretch}{1.22}\setlength{\tabcolsep}{4pt}%
  \setlength{\heavyrulewidth}{.65pt}\setlength{\lightrulewidth}{.32pt}%
  \setlength{\aboverulesep}{2.5pt}\setlength{\belowrulesep}{3pt}%
  #4\wmTableInput{#1}\notes{#3}\end{table}}

\newcommand{\plotresult}[3]{\begin{figure}[!htbp]\centering
  \exhibitsize\caption{#2}\label{fig:#1}%
  \begingroup
    \definecolor{ink}{HTML}{252423}
    \definecolor{clay}{HTML}{984553}
    \definecolor{sea}{HTML}{21496C}
    \definecolor{axisgray}{HTML}{444440}%
    \definecolor{rulegray}{HTML}{DAD9D4}%
    \definecolor{linen}{HTML}{E9E7E1}
    \ifstrequal{#1}{fluctuations}{\colorlet{sea}{ink}}{}%
    \let\definecolor\providecolor
    \let\small\footnotesize
    \input{figures/#1}\par
  \endgroup
  \notes{#3}\end{figure}}

\input{tables/numbers}

\begin{document}
\begingroup
\renewcommand{\thefootnote}{\fnsymbol{footnote}}
\renewcommand{\thempfootnote}{\fnsymbol{mpfootnote}}
\renewcommand{\theHfootnote}{title.\arabic{footnote}}
\begin{center}
  \vspace*{-.55in}
  {\huge\bfseries World Model Econometrics:\par}
  \vspace{.05in}
  {\LARGE\bfseries With an Application to Yield Curve Pricing\footnotemark[1]\par}
  \vspace{.14in}
  \begin{tabular*}{.97\linewidth}{@{\extracolsep{\fill}}cc@{}}
   \begin{minipage}[t]{.46\linewidth}\centering
    {\large Ghassane Benmir\,\footnotemark[2]}\\{\small\itshape IE University}\par\medskip
    {\large Josselin Roman\,\footnotemark[4]}\\{\small\itshape Paris School of Economics, i-MIP}
   \end{minipage} &
   \begin{minipage}[t]{.46\linewidth}\centering
    {\large Galo Nu\~no\,\footnotemark[3]}\\{\small\itshape IE University and CEPR}\par\medskip
    {\large Simon Scheidegger\,\footnotemark[5]}\\{\small\itshape University of Lausanne and LSE}
   \end{minipage}
  \end{tabular*}\par
  \vspace{.14in}
  {\large First Version: December 23, 2026\quad\textperiodcentered\quad This Version: \today\par}
  \smallskip
  {\small\itshape Working Paper\par}
\end{center}
\footnotetext[1]{Simon Scheidegger wrote part of this paper while visiting the Bank
for International Settlements (BIS) and thanks Gianni Lombardo and the BIS for
their hospitality.}
\footnotetext[2]{Department of Economics, IE University. Email:
\texttt{ghassane.benmir@ie.edu}.}
\footnotetext[3]{Department of Economics, IE University, and CEPR. Email:
\texttt{galo.nuno@ie.edu}.}
\footnotetext[4]{Paris School of Economics and Institut des Politiques
Macro\'economiques et Internationales (i-MIP). Email:
\texttt{josselin.roman@psemail.eu}.}
\footnotetext[5]{Department of Economics, University of Lausanne, and Grantham
Research Institute, London School of Economics. Email:
\texttt{simon.scheidegger@unil.ch}.}
\endgroup
\setcounter{footnote}{0}
\vspace{0in}
\begin{center}\textbf{Abstract}\end{center}
\begin{quotation}
\linespread{1.04}\small
\noindent Structural models of expectations specify how agents filter hidden
states and learn unknown parameters in real time. Estimation nests that
inference problem inside an outer search. Every candidate parameter vector or
prior distribution requires recomputing beliefs at every historical date.
Outside linear Gaussian and conjugate settings, this burden restricts what
applied work lets agents learn about. We introduce \emph{world model
econometrics}. A neural network learns the agents' belief-updating rule once
across candidate values, while the economic laws of motion stay exact.
Evaluation drops to milliseconds. One trained network serves any criterion
built on the agents' forecasts, and all estimates at the selected candidate
are recomputed without the network. We develop the framework in full for
estimating agents' initial beliefs and validate it where the exact answer is
known. In our application to postwar US interest rates, bond investors learn
about shifts between calm and volatile regimes. That extension cuts mean
squared discrepancy across 29 survey and yield-curve statistics by
\totalGain\%. In 1980Q4, investors raise expected ten-year average short rates
by \twoMove{} basis points rather than \oneMove{} without regimes, reversing
the sign of the implied change in the ten-year yield residual. We then reuse
the same network to estimate the prior on short-horizon surveys alone. That
specification raises the 1980Q4 revision to \surveyMove{} basis points and
breaks down on the yield curve.
\end{quotation}
\medskip
\noindent{\small\textit{Keywords.} World models, structural estimation,
learning, expectations, interest rates, term structure.\par}
\noindent{\small\textit{JEL classification.} C13, C45, C63, D84, E43, G12.\par}
\newpage

\section{Introduction}

Much of empirical macroeconomics and finance rests on what people believe as
history unfolds. When short-term interest rates jump, bond prices move with
investors' judgment of how much of the rise will persist. When inflation surges,
wage and price setting depend on how quickly households revise their view of
monetary policy. When professional forecasters see the same releases and still
disagree for years, their expectations reflect both what they observe and the
priors with which they entered the sample. Structural models address these
questions by writing down how agents filter unobserved states, learn about
parameters, and form forecasts from the data available at each date.

Taking such models to data is computationally difficult. Structural estimation
is a nested problem. In an outer loop, the econometrician searches over
candidate values of the model's unknowns, which may be structural parameters
of the economy, initial beliefs of the agents, or both. Every candidate
requires solving an inner problem, namely the agents' date-by-date inference
from the history observed up to each period. In linear Gaussian models with
known parameters, the Kalman filter handles the inner loop in closed form. A
few conjugate learning models admit similar shortcuts. Once temporary shocks
can switch regimes, volatility drifts, or agents learn jointly about hidden
states and several unknown parameters, closed forms disappear. Evaluating one
candidate then demands numerical integration at every date in the sample, and
optimization repeats that calculation thousands of times.

Because of this computational bottleneck, empirical work has restricted what
agents are allowed to learn about. A clear example is \citet*{fns}, hereafter
FNS, who estimate the prior beliefs of investors learning about the long-run
level of interest rates. They leave stochastic volatility out of their baseline
partly because it ``adds substantial computational complexity'' (p.~3349). They
also leave open whether heterogeneous priors account for persistent forecast
disagreement, noting that ``what we do is already very computationally
demanding'' (p.~3339). The same obstacle limits any empirical study in which
agents filter nonlinear dynamics or learn under non-conjugate uncertainty.

This paper introduces \emph{world model econometrics}, a methodology for
estimating structural models with nested agent inference. In artificial
intelligence, a world model is a neural network trained to represent how an
environment responds to actions, so an agent can test actions inside the
learned model at low cost \citep{ha}. We adapt this idea to structural
estimation. Here the environment is the agents' inference rule, which maps
historical data into real-time beliefs, and a candidate parameter or prior
vector plays the role of an action. Given a candidate and the history observed
through date $t$, the world model returns what the agents would have believed
at $t$. We train the network once across the domain of candidates, after which
each new candidate takes milliseconds.

The design draws a clean line between approximation and economic structure.
Only the updating of beliefs is learned. The laws of motion of the economic
model stay exact and turn beliefs into forecasts and asset prices, preserving
structural interpretation and counterfactuals. Because the network outputs
beliefs rather than a single loss value or fixed moment vector, one trained
world model serves any estimation criterion built on the agents' forecasts
without retraining. Training also requires no exact solutions of the agents'
problem. We simulate parameters, states, and histories from the economic model,
combine them with lightweight importance-weighted updates along the realized
data, and score the network on the probability it assigns to the latent draws.
Once the search selects a candidate estimate, we discard the network and
recompute beliefs, forecasts, and fit independently by numerical integration.
Approximation error cannot enter the reported numbers directly. It can matter
only if it steers the search to a different candidate, a selection cost we
formalize and test.

Our primary contribution is methodological. Related work applies amortized
inference to simulation models or cognitive decision tasks, yet structural
estimation with learning agents on a single macroeconomic history poses
distinct demands. We combine a shared conditional state filter, analytically
prior-modulated parameter posteriors, importance-weighted adaptation on the
realized history, exact economic laws of motion, and post-search independent
numerical integration. The framework covers state filtering with known
parameters, parameter learning under unknown priors, minimum-distance criteria,
and likelihoods. The estimator itself is classical. Bayesian updating belongs
to the agents inside the model. We develop the unknown-prior case in full.
Agents who start from different priors assign different weights to parameter
vectors, yet once parameters are fixed they agree on the distribution of hidden
states. Our world model factors around this property so candidate priors enter
analytically through a conjugate mixture representation of the likelihood, with
no numerical integration of the normalizing constant during the search.

We first test the method on the one-law model of FNS, where Kalman filtering
and quadrature give the exact answer. The exact calculation ranks the world
model's chosen prior first among 120 candidates, with a loss 0.23\% above a
direct search run over a wider parameter box. In our regime-switching extension
with a nine-dimensional prior, one evaluation takes \timeSearch{} milliseconds
with the world model against about 20 minutes by numerical integration.
Training plus a search of \switchingCalls{} candidates finish in under five
hours. A second world model trained from scratch produces nearly identical
historical estimates.

The same nested inference structure recurs across macroeconomics and finance.
One application is estimating nonlinear state-space models with shifting
regimes or volatilities, such as postwar US inflation in \citet{stock}. Another
is structural estimation of learning about aggregate consumption growth or
monetary policy credibility \citep{johannes,erceg}. A third is estimating
cross-sectional distributions of priors from survey disagreement among
forecasters who watch the same data \citep{patton}. Here we establish the
methodology carefully and carry through one full empirical application.

Our application studies yield curve pricing and the repricing of US Treasury
bonds during the Volcker tightening. Between 1980Q3 and 1980Q4, the three-month
Treasury bill rate jumped from \billStart\% to \billEnd\%, while the ten-year
zero-coupon yield climbed by \bondMove{} basis points. How much of that rise
came from higher expected short rates and how much from a changing term premium
depends on what investors are allowed to learn about. In FNS's one-law model,
temporary deviations in the short rate obey a single autoregressive law across
the postwar sample. We relax that restriction so temporary movements switch
between a calm and a volatile regime, differing in both shock variance and
persistence. Investors learn jointly about the current regime, regime
parameters, and the permanent level of rates. Each candidate in this
nine-dimensional prior space tracks a distinct Bayesian investor across 234
historical quarters.

The two-law model cuts the mean squared discrepancy across 29 survey and
yield-curve statistics by \totalGain\% relative to the re-estimated one-law
benchmark, using five additional prior parameters. More than half of the gain
comes from how short-rate forecasts respond to news. The model also reverses
the historical account of 1980Q4. The one-law investor raises the expected
average short rate over the next ten years by \oneMove{} basis points, nearly
double the move in the ten-year yield. The yield residual usually read as a
term premium must then drop by \wedgeOneMove{} basis points just as rate
volatility peaks. The two-law investor treats the jump as largely temporary and
raises expected ten-year short rates by \twoMove{} basis points, so the yield
residual rises by \wedgeTwoMove{} basis points. A controlled misspecification
experiment confirms that the restriction on learning drives this gap. When we
hand a one-law econometrician exact statistics generated by the two-law
investor, the econometrician still infers a revision of \refitMove{} basis
points. We also reuse the same trained world model to estimate the two-law
prior on Survey of Professional Forecasters (SPF) moments alone, which begin in
\surveyStart{} and run four quarters ahead. That survey-only estimate pushes
the 1980Q4 revision to \surveyMove{} basis points and drives implied
yield-curve slopes far from the data.

World models entered artificial intelligence as learned simulators for planning
and control \citep{ha}. In economics, they are only beginning to appear.
\citet{schaab2026equilibrium} use equilibrium world models to compute global
solutions of dynamic macroeconomic models.\footnote{A broader literature uses
deep learning to solve high-dimensional dynamic models beyond grid methods; see
\citet{azinovic} and \citet{maliar} for methods, the survey by \citet{fvnp},
and the textbook treatment in \citet{scheidegger}.
\citet{querabofarull2026scalable} propose a learned simulator architecture for
economies that they term economic world models.} Our focus is structural estimation rather than solution. Our training
procedure builds on simulation-based and amortized Bayesian inference
\citep{cranmer,greenberg,elsemueller}, adapted to approximate agents inside a
structural model along a single historical sample while keeping the laws of
motion exact and verifying the chosen estimate independently. Elsewhere in
structural estimation, neural networks have served as adversarial criteria
\citep{kaji} or as direct surrogates mapping parameters to model outcomes
\citep{surrogates}. Closest in spirit outside economics is \citet{straub}, who
train amortized Bayesian actors to infer subjects' priors and costs from
behavior in perception and motor tasks.

On the empirical side, our application connects to a long literature on regime
shifts, learning, and term premia. \citet{hamilton} showed that modeling the
October 1979 policy shift as a regime change improves the expectations
hypothesis, while \citet{bekaert}, \citet{ang}, \citet{bansal}, and
\citet{dai} embed regime switching in dynamic term-structure models.
\citet{BulkleyGiordani2011} demonstrate that Bayesian parameter learning under
structural breaks helps explain expectations-hypothesis rejections, and
\citet{johannes} study joint learning over states, parameters, and models for
consumption growth. Our investors solve a signal-extraction problem closely
related to imperfect policy credibility in \citet{kozicki}, \citet{erceg}, and
\citet{goodfriend}. For term-premium measurement, \citet{kim} and \citet{crump}
discipline yield-curve decompositions with surveys, \citet{cieslak} links bond
return predictability to short-rate forecast errors without time-varying risk
premia, and \citet{bauer} show how assumptions on drifting long-run rates alter
estimated premia. We hold the survey and yield data fixed and isolate how the
estimated history shifts when investors can entertain regime changes.

Section~\ref{sec:primer} introduces world models in plain language for readers
unfamiliar with the concept. Section~\ref{sec:wm} formalizes world model
econometrics in general and works out the unknown-prior case.
Section~\ref{sec:model} sets up the yield-curve application, and
Section~\ref{sec:validation} evaluates accuracy and runtime.
Section~\ref{sec:history} examines what the two investors learn over the
postwar period and probes the model's limits, Section~\ref{sec:survey} tests
what short-horizon surveys alone identify, and Section~\ref{sec:conclusion}
concludes.

\section{World models: a primer for economists}\label{sec:primer}

Readers already familiar with world models can proceed directly to
Section~\ref{sec:wm}. For general-interest economists, this section explains
without equations what a world model is, how we adapt it to structural
estimation, and how it differs from more familiar uses of machine learning in
economics.

In artificial intelligence, an agent trying to learn a complex skill faces a
simple constraint: acting in the real environment is slow or costly. A world
model solves this by learning a compact internal simulator of how the
environment reacts to actions, allowing the agent to practice inside the
simulator before acting in reality \citep{ha}. Physical robots in \citet{wu},
for example, learn how their joints and balance respond to motor commands and
then practice walking inside that learned model. Economists use structural
models in much the same spirit whenever they evaluate counterfactual policies
before enacting them.

\begin{figure}[!htbp]\centering
  \exhibitsize\caption{The architecture of a world model}\label{fig:architecture}%
  \begingroup
  \definecolor{ink}{HTML}{252423}\definecolor{sea}{HTML}{21496C}%
  \definecolor{axisgray}{HTML}{444440}\definecolor{rulegray}{HTML}{DAD9D4}%
  \begin{tikzpicture}[x=.0025\linewidth,y=1pt,inner sep=0pt,outer sep=0pt,
    line cap=round,line join=round,text=ink,font=\footnotesize,
    flow/.style={->,>=stealth,draw=axisgray,line width=.6pt},
    box/.style={draw=axisgray,line width=.45pt,fill=white,align=center,
      inner sep=3pt,minimum height=34pt},
    part/.style={box,draw=sea,minimum width=.30\linewidth},
    side/.style={box,minimum width=.19\linewidth},
    tall/.style={box,minimum height=82pt}]
  \path (0,0) -- (399,0);
  \node[anchor=west,text=sea,font=\small\bfseries] at (1,272) {A};
  \node[anchor=west,font=\small\bfseries] at (16,272)
    {A world model in artificial intelligence};
  \draw[sea,line width=.55pt,fill=sea!4] (96,149) rectangle (238,254);
  \node[text=sea,font=\footnotesize\bfseries] at (167,245) {World model};
  \node[side] (envA) at (44,220) {\textbf{Environment}\\A video game};
  \node[part] (vis) at (167,220) {\textbf{Vision}\\Compresses each observation};
  \node[part] (mem) at (167,172) {\textbf{Memory}\\Predicts what comes next};
  \node[tall,minimum width=.27\linewidth] (ctl) at (326,196)
    {\textbf{Controller}\\Chooses the action from\\the compressed observation\\and
    the state of the memory};
  \draw[flow] (envA.east) -- (vis.west);
  \draw[flow] (vis.south) -- (mem.north);
  \draw[flow] (vis.east) -- (vis.east -| ctl.west);
  \draw[flow] (mem.east) -- (mem.east -| ctl.west);
  \draw[flow] (ctl.south) -- (326,134) -- (44,134) -- (envA.south);
  \draw[flow] (167,134) -- (mem.south);
  \fill[axisgray] (167,134) circle[radius=1.1pt];
  \node[text=axisgray] at (250,141.5) {Action};
  \draw[rulegray,line width=.36pt] (1,120) -- (399,120);
  \node[anchor=west,text=sea,font=\small\bfseries] at (1,104) {B};
  \node[anchor=west,font=\small\bfseries] at (16,104)
    {The world model of this paper};
  \draw[sea,line width=.55pt,fill=sea!4] (96,-19) rectangle (238,86);
  \node[text=sea,font=\footnotesize\bfseries] at (167,77) {World model};
  \node[side] (hist) at (44,52) {\textbf{Observed history}\\Held fixed};
  \node[part] (sum) at (167,52) {\textbf{Summary}\\of the history up to each date};
  \node[part] (bel) at (167,4)
    {\textbf{Beliefs of the agents}\\Parameters and hidden states};
  \node[tall,minimum width=.165\linewidth] (law) at (287,28)
    {\textbf{Economic}\\\textbf{model}\\Laws of motion\\turn beliefs\\into forecasts};
  \node[tall,minimum width=.165\linewidth] (srch) at (364,28)
    {\textbf{Search}\\Compares model\\and data, picks\\the next\\candidate};
  \draw[flow] (hist.east) -- (sum.west);
  \draw[flow] (sum.south) -- (bel.north);
  \draw[flow] (bel.east) -- (bel.east -| law.west);
  \draw[flow] (law.east) -- (srch.west);
  \draw[flow] (srch.south) -- (364,-34) -- (167,-34) -- (bel.south);
  \node[text=axisgray] at (266,-26.5) {Candidate};
  \node[text=axisgray] at (200,-52) {After the search, the results at the
    selected candidate are recomputed without the world model.};
  \end{tikzpicture}\par
  \endgroup
  \notes{Panel A follows \citet{ha}. Vision and memory are neural networks
  trained on recorded play, and the controller can be trained inside the
  environment that they generate. Panel B shows the counterpart in this
  paper. The networks of the world model are trained on histories simulated
  from the economic model and on the observed history. The laws of motion of
  the economic model are not learned. Shaded areas mark the world
  model.}\end{figure}
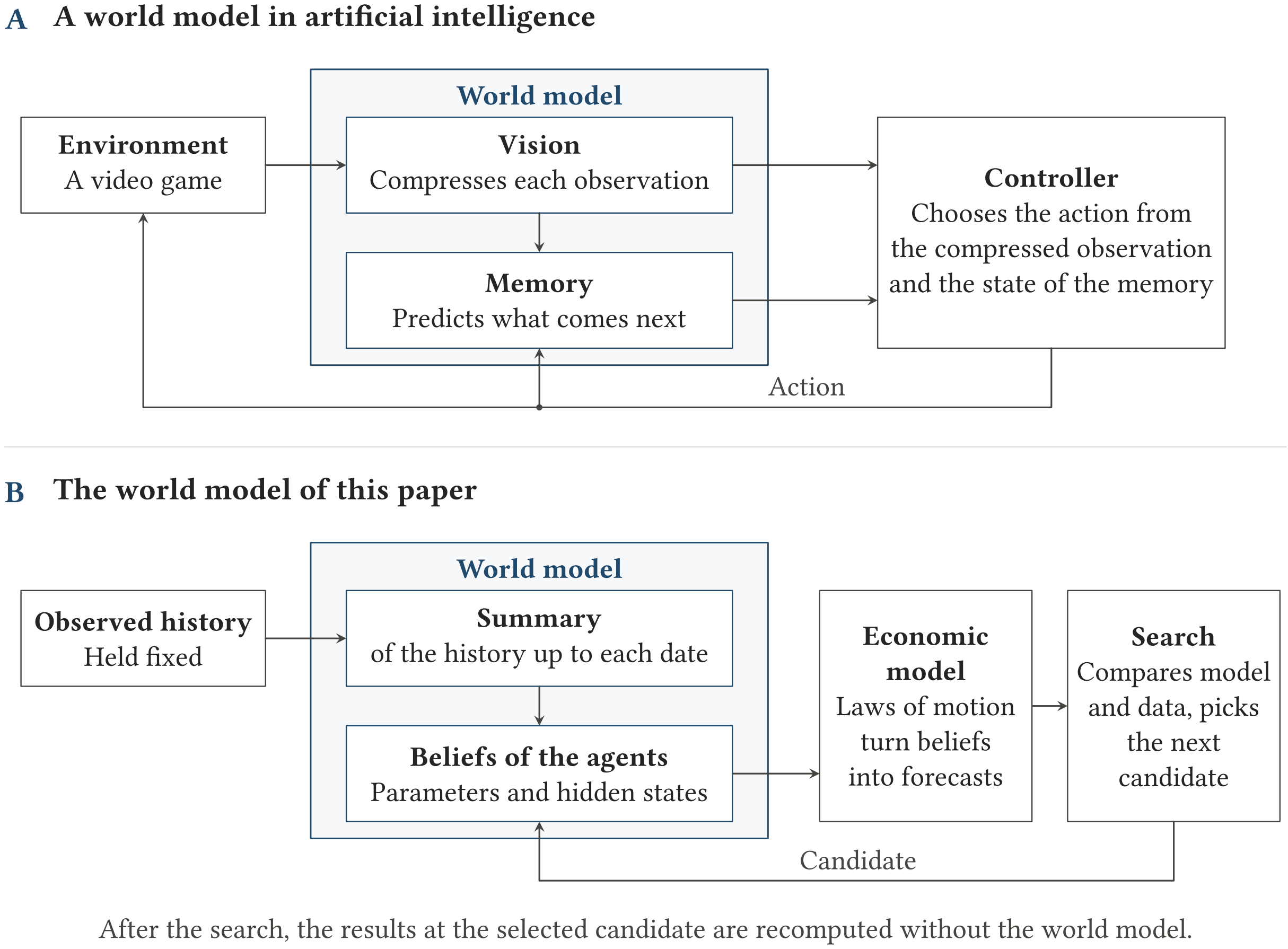

Panel~A of Figure~\ref{fig:architecture} sketches the canonical architecture of
\citet{ha} for an agent playing video games. Three components interact. A
vision network compresses each raw screen frame into a low-dimensional summary.
A memory network takes that summary together with the chosen action and
predicts how the compressed state evolves next. A lightweight controller then
picks actions from the compressed frame and the memory state. Vision and memory
jointly form the world model, trained on recorded play. Once trained, the
controller can be optimized almost entirely inside the simulated world they
generate.

Adapting this idea to structural estimation involves an important inversion
(Panel~B and Table~\ref{tab:dictionary}). A game-playing agent does not know
the rules of the game and must learn them from pixels. An economist already
knows the laws of motion of the structural model. What is computationally costly is the \emph{mind of the agent} inside that
model, namely how Bayesian beliefs over hidden states and parameters evolve as
historical data arrive. In our setup, the econometrician's search algorithm
acts as the controller, each candidate parameter vector or prior is an action,
and the world model represents the agents' inference rule. We hold the observed
history fixed. Neural networks compress the data available up to each date and
map that summary together with the candidate into date-by-date beliefs. The
exact laws of motion then convert those beliefs into forecasts and bond yields,
which the search compares against empirical targets to propose the next
candidate.

This division of labor brings speed while keeping the economic structure
intact. In our yield-curve application, computing an investor's beliefs by
numerical integration takes about 20 minutes for one candidate prior, whereas
the trained world model returns them in \timeSearch{} milliseconds. That speed
makes a search over \switchingCalls{} candidates feasible. Once the search
selects a prior, we discard the network and recompute beliefs and moments by
numerical integration, so every empirical figure reported in the paper rests on
the economic model rather than on a neural approximation.

\begin{table}[!htbp]\raggedright
  \exhibitsize\caption{World models in artificial intelligence and in
  econometrics}\label{tab:dictionary}%
  \renewcommand{\arraystretch}{1.22}\setlength{\tabcolsep}{4pt}%
  \setlength{\heavyrulewidth}{.65pt}\setlength{\lightrulewidth}{.32pt}%
  \setlength{\aboverulesep}{2.5pt}\setlength{\belowrulesep}{3pt}%
\begin{tabular*}{\linewidth}{@{\extracolsep{\fill}}
  >{\raggedright\arraybackslash}p{.12\linewidth}
  >{\raggedright\arraybackslash}p{.24\linewidth}
  >{\raggedright\arraybackslash}p{.27\linewidth}
  >{\raggedright\arraybackslash}p{.29\linewidth}@{}}
\toprule
 & \bfseries Artificial intelligence & \bfseries World model econometrics &
 \bfseries Our application \\
\midrule
Environment & A video game & The inference problem of the agents & An
investor who learns about short rates \\
Action & A move in the game & A candidate for the estimate & A candidate
prior of the investor \\
Response & What comes next in the game & The beliefs of the agents at each
date & Beliefs about the regime, the permanent component and the parameters
in each quarter \\
Learned & How the game responds to moves & How beliefs depend on the
candidate and on the data & Bayes' rule along the history of bill rates, for
all priors in the range searched \\
Kept exact & Nothing & The laws of motion of the economic model & The laws of
motion of the short rate \\
Use & Train a controller inside the learned model & Search over candidates,
then recompute without the network & Select a prior, then recompute by
numerical integration \\
\bottomrule
\end{tabular*}
\notes{The first column lists the elements of a world model. The second
describes them in the setting of \citet{ha}, the third in the general method
of Section~\ref{sec:wm} and the fourth in the application of
Section~\ref{sec:model}.}\end{table}

Keeping the laws of motion outside the network also distinguishes world model
econometrics from other approaches to estimation and prediction
(Table~\ref{tab:methods_compare}). Closed-form filters such as the Kalman
filter preserve exact structure and run quickly, yet they break down once
regimes switch and several parameters are unknown. Numerical integration and
particle filters handle those nonlinearities at exact precision, but they solve
the agents' problem one candidate at a time, multiplying the cost across a
search. A reduced-form network trained directly on returns or survey forecasts
can fit historical series closely, yet it cannot tell us what investors would
have forecast had they expected volatile spells to end sooner. A deep surrogate
trained to map candidate parameters straight to a vector of moments or a loss
value speeds up one estimation, but it ties the approximation to a single
criterion and must be retrained whenever the econometrician changes weights or
subsets of moments. Because a world model approximates beliefs themselves, one
trained network enforces cross-horizon consistency through the structural
equations and carries over directly to new estimation criteria.
Section~\ref{sec:survey} illustrates this by re-estimating the model on survey
data alone.

\begin{table}[!tbp]\raggedright
  \exhibitsize\caption{Approaches to estimating models with hidden states and
  learning}\label{tab:methods_compare}%
  \renewcommand{\arraystretch}{1.22}\setlength{\tabcolsep}{4pt}%
  \setlength{\heavyrulewidth}{.65pt}\setlength{\lightrulewidth}{.32pt}%
  \setlength{\aboverulesep}{2.5pt}\setlength{\belowrulesep}{3pt}%
\begin{tabular*}{\linewidth}{@{\extracolsep{\fill}}
  >{\raggedright\arraybackslash}p{.20\linewidth}
  >{\raggedright\arraybackslash}p{.13\linewidth}
  >{\raggedright\arraybackslash}p{.18\linewidth}
  >{\raggedright\arraybackslash}p{.21\linewidth}
  >{\raggedright\arraybackslash}p{.18\linewidth}@{}}
\toprule
\bfseries Method & \bfseries Structural laws & \bfseries Non-Gaussian learning &
\bfseries Cost per candidate & \bfseries Reused across criteria \\
\midrule
Kalman and conjugate filters & Exact & Linear or conjugate cases only &
Closed form, milliseconds & Yes \\
Particle filters and numerical integration & Exact & Yes & High, solved anew
per candidate & Re-run for each search \\
Direct surrogates of moments or loss & Implicit in the surrogate & Yes, via
model evaluations & Milliseconds after training & Reweights fixed moments only; no new horizons or states \\
Reduced-form machine learning & Omitted & Fits observables directly &
Milliseconds after training & Not structural \\
World model econometrics & Exact & Yes & Milliseconds in search; verified
without the network & Yes, yields beliefs, new horizons, and any criterion \\
\bottomrule
\end{tabular*}
\notes{Compares how five approaches handle structural estimation when agents
filter hidden states and learn about parameters. World model econometrics
approximates the agents' belief-updating rule during the search and recomputes
results at the selected estimate by numerical integration.}\end{table}

The structural model itself supplies the training examples needed to recover
unobserved beliefs. We sample candidate priors, draw parameters from them, and
simulate paths of hidden states and observable data for which the true latent
values are known. The network is scored on the probability it assigns to those
latent draws, which drives it toward Bayes' rule. Intuitively, among all
simulated histories resembling a given path, the fraction ending in a volatile
regime is the posterior probability a Bayesian investor assigns to that regime.
Because simulated trajectories rarely match one postwar history closely, we
supplement simulation with cheap weighted updates along the observed data. The
economic model weights candidate explanations without requiring a full
numerical integration during training.

A simple discrete example shows why this structure scales across candidate
priors. Suppose an investor entertains only two candidate laws, $H$ and $L$,
and assigns initial probability $p$ to $H$. Conditional on the observed history
of rates, law $H$ implies a ten-year forecast of 8\% and law $L$ implies 6\%,
while the data favor $H$ over $L$ by a likelihood ratio of 3. By Bayes' rule,
the posterior probability of $H$ is $3p/(1+2p)$, and the investor's forecast is
the weighted average of 8\% and 6\% under that posterior. Changing the initial
belief $p$ alters neither the likelihood ratio nor the two conditional
forecasts. Both objects are shared across every investor. Section~\ref{sec:wm}
formalizes this structure for continuous parameters and Markov regimes and sets
out how we verify the selected estimate.

\section{World model econometrics}\label{sec:wm}

\subsection{The general problem}\label{sec:general}

Consider a structural model in which agents observe a time series
$y_1,y_2,\dots$ and must infer an unobserved state $z_t$ (which may combine
continuous variables and discrete regimes), possibly alongside unknown
parameters $\theta$ governing the laws of motion. Write $y^t=(y_1,\dots,y_t)$
for the causal history through date $t$. At each period the agents hold a
posterior distribution $p_t^\xi(z_t,\theta\mid y^t)$ delivered by Bayes' rule
from their model and initial beliefs. The vector $\xi$ collects every unknown
the econometrician seeks to estimate, including structural parameters known to
the agents, hyperparameters of the agents' prior over $\theta$, or both. If
agents know $\theta$, then $p_t^\xi$ concentrates on that parameter value and
$\xi$ simply equals $\theta$. If agents learn about $\theta$, then $\xi$
indexes their initial beliefs.

Beliefs enter observables because expectations, prices, and decisions average
over them. Let $B_h(y^t,z_t,\theta)$ denote the conditional expectation of an
outcome $h$ periods ahead when the current state and parameters are known. The
economic laws of motion give $B_h$ directly, often in closed form. Integrating
over the agents' beliefs yields the $h$-step forecast
\begin{equation}
 f_t^\xi(h)=\int B_h(y^t,z_t,\theta)\,p_t^\xi(dz_t,d\theta\mid y^t),
 \label{eq:forecast}
\end{equation}
where the integral includes summation over discrete components of $z_t$.

From the data the econometrician computes empirical statistics $d_k$, such as
survey-forecast moments or asset-pricing regression slopes, and maps the
model's historical forecasts~\eqref{eq:forecast} into their model counterparts
$g_k(\xi)$. Estimation solves the classical minimum-distance problem
\begin{equation}
 J(\xi)=\sum_k w_k\big[g_k(\xi)-d_k\big]^2
 \label{eq:criterion}
\end{equation}
for weights $w_k$, nesting indirect inference with auxiliary regression slopes
\citep{smith,gourieroux}. Maximum likelihood shares the exact same structure,
since each period's predictive density integrates over $p_t^\xi$.

This defines two nested problems. Inside, agents infer $(z_t,\theta)$ from
$y^t$ at every date $t$. Outside, the econometrician uses the entire sample to
minimize $J(\xi)$. Evaluating $J$ at a single candidate therefore solves the
inner inference problem at all dates. When the state-space model is linear
Gaussian with known parameters, the Kalman filter handles this in closed form,
and a narrow set of conjugate learning models is similarly tractable. Outside
those cases, each candidate calls for numerical integration over states and
parameters at every date. Methods such as particle filtering solve the inner
problem one candidate at a time, so their cost scales linearly with the number
of function evaluations unless calculations can be shared across $\xi$.

\subsection{The method in four steps}\label{sec:steps}

World model econometrics amortizes the inner inference problem across the
search domain. A neural network takes a candidate $\xi$ and a causal history
$y^t$ and outputs an approximation to $p_t^\xi$. The procedure has four steps:
\begin{enumerate}
\setlength{\itemsep}{2pt}
\item Specify the structural laws of motion, the candidate family indexed by
$\xi$, and the target statistics or likelihood.
\item Train the world model once across the search domain of $\xi$, combining
histories simulated from the economic model with weighted updates along the
observed sample (Section~\ref{sec:training}).
\item Search over $\xi$ using the trained world model to supply date-by-date
beliefs, inserting those beliefs into the exact forecast
map~\eqref{eq:forecast} to evaluate $J(\xi)$.
\item Set the world model aside, recompute beliefs, forecasts, and $J$ at the
chosen estimate $\chosen$ by numerical integration, and assess selection error
against competing candidates.
\end{enumerate}

Training occurs once in step~2. Steps~3 and~4 can be rerun for alternative
weights or statistics with no retraining, because the network learns beliefs
rather than a particular objective. Keeping $B_h$ outside the network also
forces forecasts across horizons to stem from a single coherent belief
distribution, something a direct surrogate mapping $\xi$ to $g_k(\xi)$ does
not guarantee.

\subsection{Unknown initial beliefs: what agents with different priors share}
\label{sec:bayes}

We now specialize to the case carried through the application, where agents
agree on the laws of motion and $\xi$ indexes their initial prior density
$\pi_\xi(\theta)$ over unknown parameters $\theta$. Let $L_t(\theta)$ denote
the likelihood of $y^t$ given $\theta$. Bayes' rule gives the date-$t$
parameter posterior
\begin{equation}
 \pi_t^\xi(\theta)=
 \frac{L_t(\theta)\pi_\xi(\theta)}
 {\int L_t(u)\pi_\xi(u)\,du}.
 \label{eq:bayes}
\end{equation}
Agents with different priors weight parameter values differently,
yet conditional on $\theta$ they agree completely on the filtered state
distribution $F_t(dz_t\mid\theta)$. Joint beliefs therefore factor as
\begin{equation}
 p_t^\xi(dz_t,d\theta\mid y^t)=F_t(dz_t\mid\theta)\,\pi_t^\xi(\theta)\,d\theta,
 \label{eq:factor}
\end{equation}
where neither $L_t$ nor $F_t$ depends on $\xi$.

Define the conditional forecast given parameters by
$b_{th}(\theta)=\int B_h(y^t,z_t,\theta)\,F_t(dz_t\mid\theta)$, which is also
common across priors. For any second prior $\xi'$ whose support lies within
that of $\xi$, let $r(\theta)=\pi_{\xi'}(\theta)/\pi_\xi(\theta)$ be the
prior density ratio. Substituting~\eqref{eq:bayes} and~\eqref{eq:factor} into
equation~\eqref{eq:forecast} yields the exact reweighting identity
\begin{equation}
 f_t^{\xi'}(h)-f_t^\xi(h)=
 \frac{\operatorname{Cov}_{\pi_t^\xi}\big(b_{th}(\theta),\,r(\theta)\big)}
 {\mathrm{E}_{\pi_t^\xi}[r(\theta)]}.
 \label{eq:cov_reweight}
\end{equation}
Two priors produce different forecasts only when their ratio covaries with the
conditional forecast under the posterior. Equation~\eqref{eq:cov_reweight} also
explains why naive importance reweighting of a single parameter bank struggles
across a high-dimensional prior space. Over a long time series, a distant prior
$\xi'$ can place mass in regions where $\pi_t^\xi$ has negligible density,
making $r(\theta)$ erratic and collapsing effective sample size.

Our world model mirrors equation~\eqref{eq:factor} in two parts. The first
component, $Q$, represents parameter beliefs. From a causal neural summary of
$y^t$, it approximates the likelihood, multiplies that approximation by the
prior $\pi_\xi(\theta)$, and normalizes analytically. Although the true
likelihood does not depend on $\xi$, letting the approximate likelihood depend
on $\xi$ concentrates mixture components where $\pi_\xi$ places mass and avoids
the weight degeneracy of a single fixed proposal. The second component, $F$,
approximates $F_t(dz_t\mid\theta)$ from its own causal summary of $y^t$ and
takes no prior input. Both data summaries are computed once along the observed
history and reused across every candidate prior.

Analytical prior updating comes from the functional form of $Q$. We express
the approximate likelihood as a mixture of products of normal and beta
densities matching the prior families. Multiplying this mixture by
$\pi_\xi(\theta)$ yields a mixture in the same family whose normalized weights
have closed forms, avoiding numerical integration of the normalizing constant
during the search (Appendix~\ref{app:wm}). Accuracy at any given prior remains an empirical
matter, examined in Section~\ref{sec:validation}. In principle, a direct
search could exploit the same factorization by drawing parameters once and
reweighting them across priors, an alternative we discuss in
Section~\ref{sec:time}.

Two special cases show how this construction nests standard settings. When agents know $\theta$ and only filter a hidden state, $\xi=\theta$ and $Q$
drops out. In that case $F$ alone acts as an amortized nonlinear filter across
the parameter space, replacing repeated particle-filter runs during step~3
while step~4 verifies the selected $\theta$ with a high-precision filter. Because $F$ does not depend on $\xi$, our two-law network automatically trains
such a filter, though we do not use it on its own here. When $\theta$ is low-dimensional, on the other hand, $L_t$ and $F_t$ can be evaluated once on a quadrature grid
and reweighted exactly for any prior. Our one-law benchmark has this
structure, supplying an exact ground truth for testing the world model
(Section~\ref{sec:acc_one}). With seven parameters in the two-law model,
quadrature grids become impractical.

\subsection{Training}\label{sec:training}

Training proceeds without ever computing exact numerical posteriors on the
observed sample. On simulated data, we sample a candidate prior $\xi$, draw parameters $\theta$
from $\pi_\xi$, and simulate states and observables from the structural
equations. We then pass the simulated observables and $\xi$ to the world model
and maximize the log probability it assigns to the drawn $\theta$ and $z_t$.
Because the expected log score is strictly maximized by the true conditional
distribution, this objective drives $(Q,F)$ toward exact Bayesian inference
over the prior domain (Appendix~\ref{app:wm}). Forward simulation for amortized
inference draws on \citet{greenberg}, and varying the prior during training
follows \citet{elsemueller}, except that here the prior itself is the object of
estimation.

Because simulated trajectories seldom resemble a single realized postwar
history closely, we pair simulation with targeted training along the observed
data. At a chosen date $t$, we propose candidate explanations consisting of
parameter draws and hidden-state paths, score each explanation up to a
normalizing constant using the structural likelihood and prior, adjust for the
proposal density, and train $(Q,F)$ on the resulting importance weights. A
small number of draws suffices at each gradient step (Appendix~\ref{app:wm}),
so training remains fast and self-contained.

Information discipline matters throughout. Every neural summary at date $t$
reads observations through $t$ alone, keeping future outcomes out of agents'
beliefs. We do allocate extra observed-history training batches to priors that
currently fit the empirical statistics well, because approximation errors near
the optimum are the ones that can distort $\chosen$. The empirical statistics
guide where training invests accuracy, never what the agents know. That
targeting also explains why verification must inspect candidates chosen
independently of the world model's own ranking.

\subsection{Search and verification}\label{sec:verify}

We hold the trained world model fixed and search over $\xi$ by generating the
forecast history~\eqref{eq:forecast}, forming the statistics $g_k(\xi)$, and
minimizing the approximate criterion $\approxloss(\xi)$. At the winning
candidate $\chosen$, we discard both networks and recompute beliefs,
forecasts, and $J(\chosen)$ by numerical integration. Every historical series
and fit metric reported for the application comes from this independent
recomputation.

Approximation error can hurt an empirical study in only two ways. It can
distort forecasts at $\chosen$, or it can steer the search to a suboptimal
candidate. Independent recomputation eliminates the first error at $\chosen$.
To assess the second, we follow the verification-and-validation framework of
\citet{roy} and the broad-and-local testing logic of
\citet[Section~4.3]{renner}. On any test set $\mathcal B$ containing $\chosen$
where numerical integration can be run, the selection cost is
\begin{equation}
 C(\mathcal B)=J(\chosen)-\min_{\xi\in\mathcal B}J(\xi).
 \label{eq:regret}
\end{equation}
Small selection cost does not require uniform accuracy everywhere. A constant
level shift in $\approxloss$ preserves rankings, and large errors at
poor-fitting candidates are benign provided those candidates remain clearly
dominated. Let $\epsilon$ denote the larger of $|\approxloss(\xi)-J(\xi)|$ at
$\chosen$ and at the true minimizer of $J$ in $\mathcal B$, and let
$\delta=\approxloss(\chosen)-\min_{\xi\in\mathcal B}\approxloss(\xi)\geq 0$
measure any optimization shortfall of the search on $\mathcal B$. Then
\begin{equation}
 0\leq C(\mathcal B)\leq 2\epsilon+\delta.
 \label{eq:bound}
\end{equation}
The bound separates neural approximation error ($2\epsilon$) from incomplete
optimization ($\delta$). When $\chosen$ minimizes $\approxloss$ on $\mathcal B$
we have $\delta=0$, and equality holds at $2\epsilon$ only if the world model
understates the loss of its choice and overstates that of the best rival by the
same margin. In the application, $\mathcal B$ contains 120 priors in the
one-law benchmark and two priors in the two-law extension
(Section~\ref{sec:validation}).

A credible test set $\mathcal B$ combines leading finalists from the search
with candidates chosen independently of $\approxloss$, guarding against good
regions overlooked during training. Verification succeeds when $C(\mathcal B)$,
accounting for numerical integration noise in $J$, stays within a preset
tolerance. Economic stability matters as well. If two candidates achieve nearly
identical fit while implying conflicting belief histories, the moments alone
cannot resolve the economic question. We therefore compare the main historical
quantities alongside $J$ across verified candidates.

\subsection{Scope and requirements}\label{sec:scope}

The four-step workflow applies well beyond estimating a single representative
prior. When agents know the parameters and filter only a latent state, $\xi$
is the structural parameter vector, the world model reduces to $F$, and
step~3 performs classical estimation of a nonlinear state-space model by
minimum distance or maximum likelihood. When agents learn, $\xi$ may combine
known structural parameters with prior hyperparameters. Because one trained
network covers an entire prior family, the same model can also evaluate a
cross-section of forecasters who observe common data from heterogeneous
initial beliefs, or re-estimate a model under a new criterion as in
Section~\ref{sec:survey}. When observed-history training focuses on candidates
favored by an initial criterion, accuracy can degrade if a new criterion moves
far away, making step~4 indispensable.

Three practical requirements define the boundary of the method. First, the
structural laws must map beliefs into observables. Here that map is direct:
forecasts average over beliefs, and yields average forecasts plus a constant.
In equilibrium models where beliefs feed back into endogenous prices or
choices that agents then observe, step~3 would have to be coupled with a
solution method. Second, training needs a way to generate belief examples. Under Bayes' rule
this comes from forward simulation, paired with tractable path densities for
observed-history weighting (supplied here by the conditionally Gaussian
structure). Non-Bayesian updating rules fit steps~1, 3, and~4 unchanged,
provided step~2 can generate examples from the posited rule. Third, step~4
requires an independent numerical check at $\chosen$, however slow. When a
direct search is already fast, a world model adds nothing, as our one-law
benchmark confirms (Section~\ref{sec:time}).

Finally, world model econometrics accelerates evaluation of the objective
without altering the statistical properties of the underlying estimator.
Identification and sampling uncertainty remain governed by standard
minimum-distance or likelihood theory. Our empirical application focuses on
point estimates and leaves standard errors aside (Section~\ref{sec:quiet}).

\section{Application: learning about interest rates}\label{sec:model}

A rise in the bill rate can mean two different things to an investor planning
to roll over bills for ten years. If the level around which short rates
fluctuate has shifted upward, almost every future rollover will earn more. If
rates have entered a spell of unusually large temporary swings, today's bill
pays more while rollovers several years ahead are barely affected. In the
autumn of 1980, investors had grounds for both readings: nominal rates had
drifted upward for two decades, yet the bill rate had already spiked to a
similar height early that year and fallen back by summer. We now apply world
model econometrics to this problem, comparing the one-law benchmark of FNS
against a two-law extension with unobserved regime shifts.

\subsection{The investor's model}\label{sec:investor}

An investor observes the short rate once a quarter. Let $t$ index
quarters and let $y_t$ denote the annualized three-month Treasury bill
rate, in percentage points. The investor writes the rate as the sum of
a permanent component $m_t$ and a temporary component $x_t$,
\begin{align}
 y_t &= m_t+x_t, \label{eq:level}\\
 m_t &= m_{t-1}+\eta_t, \label{eq:trend}\\
 x_t &= \rho_{s_t}x_{t-1}+\varepsilon_t. \label{eq:transitory}
\end{align}
The persistence $\rho_{s_t}$ of a temporary deviation depends on an
unobserved regime $s_t$, as does the variance of the innovation
$\varepsilon_t$. There are $K$ regimes, which follow a first-order
Markov chain with transition probability $P_{ij}$ from regime $i$ to
regime $j$. Conditional on the regime path, the innovations $\eta_t$ and
$\varepsilon_t$ are normal with mean zero and independent of each other
and over time. Let $q$ denote the variance of $\eta_t$ and $v_j$ the
variance of $\varepsilon_t$ in regime $j$, and assume $|\rho_j|<1$ in
every regime. A shock to $m_t$ shifts the level to which the investor
expects rates to return, while a shock to $x_t$ fades at a speed that
depends on the regimes that follow.

The case $K=1$ is the model of FNS, which we call the one-law model. The
case $K=2$ is the two-law model. We call the regime with the smaller $v_j$ calm and the other
volatile. The labels describe innovations to the temporary component, so
a high interest rate need not indicate a volatile regime. We do not
require deviations to be less persistent in the volatile regime. Whether
the two features go together is left to the data.

The distinction between permanent and temporary news drives our results,
and a simple calculation shows how. Suppose the investor knows the
parameters, last period's components and the current regime. A surprise
of one percentage point in the bill rate then raises the estimate of its
permanent component by $q/(q+v_j)$ percentage points. In a volatile
regime even a large surprise says little about the long run, and if
$\rho_j$ is low the temporary part of the surprise also dissipates
quickly while that regime lasts. In the actual inference problem the
investor observes neither the components nor the regime, and the
surprise itself changes the probability assigned to each regime.

In the notation of Section~\ref{sec:wm}, the hidden state is
$z_t=(s_t,m_t)$, since the bill rate and the permanent component determine
the temporary one. The vector $\theta$ collects the autoregressive
coefficients, innovation variances and transition probabilities, and $\xi$
indexes the investor's initial distribution over $\theta$, the prior. The
investor updates beliefs about $\theta$, $m_t$ and $s_t$ from the history of
rates through $t$. Write $E_t^\xi$ for the expectation under the resulting
posterior and $f_t(h)=E_t^\xi y_{t+h}$ for the forecast $h$ quarters ahead,
with $f_t(0)=y_t$. We omit the superscript $\xi$ on forecasts from here on. As the horizon grows, temporary
movements die out and the forecast approaches $E_t^\xi m_t$. Temporary movements can
still matter a great deal over the life of a ten-year bond. With one law
and a known persistence $\rho$, for example,
$f_t(h)=E_t^\xi m_t+\rho^h(y_t-E_t^\xi m_t)$, and a slowly decaying
deviation affects many of the forty quarterly rates that enter a ten-year
yield.

\subsection{What surveys and bond prices measure}\label{sec:evidence}

We use the quarterly data assembled by FNS.\footnote{The source is
\href{https://doi.org/10.7910/DVN/JQDGJN}{Farmer, Nakamura and Steinsson
(2024), Replication Data for \emph{Learning about the Long Run}},
Harvard Dataverse.} The bill rate runs from 1951Q2 through 2019Q4, a
total of 275 observations. The first 41 enter the investor's information
set before we score any forecast, which leaves 234 forecast dates
beginning in 1961Q3. Each statistic uses only the dates for which both
the forecast or yield and the required outcome are available.

Our survey evidence consists of the mean forecasts in the Survey of
Professional Forecasters (SPF) of the quarterly
average bill rate one to four quarters ahead, starting in
\surveyStart{}.\footnote{Since 1992 the first-quarter survey has also asked
for the average bill rate over the next ten years (\texttt{BILL10} in the
\href{https://www.philadelphiafed.org/surveys-and-data/bill10}{SPF data
files} of the Federal Reserve Bank of Philadelphia). We do not use these
responses, so that our estimates rest on the same 29 statistics as those
of FNS. The responses measure the object we reconstruct and would be a
natural addition to the evidence. They begin nine years after the last
quarter in which our two-law investor considers the volatile regime more
likely than not (\lastVol{}).}
Following FNS, we approximate the information available at the survey
date by the average rate in the quarter of the survey, although part of
that quarter still lies ahead when the survey is taken. Both investors are
subject to the same convention.

For each horizon, let $e_t(h)=y_{t+h}-f_t(h)$ denote the eventual
forecast error. We measure its mean and estimate three slopes. The first
comes from a regression of the error on its value $h$ quarters earlier
and the second from a regression of the realization on the forecast. The
third comes from a regression of the error on the most recent revision
to the forecast for the same quarter, as in \citet{cg},
\begin{equation}
 e_t(h)=a_h+b_h\big[f_t(h)-f_{t-1}(h+1)\big]+u_t(h).
 \label{eq:revision}
\end{equation}
Here $a_h$ is an intercept and $u_t(h)$ the regression residual. A
positive $b_h$ means that upward revisions tend to be followed by errors
in the same direction, so forecasts respond too little to news from the
standpoint of an econometrician who sees the whole sample. The longest
horizon available for a revision is three quarters. The four means, the
eight slopes from the first two sets of regressions and the three
revision slopes give fifteen survey statistics. We construct them from
the SPF and from each investor's forecasts using the same realizations
of the bill rate.

The yield curve extends the horizon to ten years. Let $n$ denote the
maturity in quarters of a zero-coupon bond. Following FNS, we translate
forecasts into yields with a premium $c_n$ that differs across
maturities and is constant over time,
\begin{equation}
 R_t(n)=A_t(n)+c_n,\qquad
 A_t(n)=\frac{1}{n}\sum_{h=0}^{n-1} f_t(h).
 \label{eq:yield}
\end{equation}
The expectations component $A_t(n)$ includes today's bill rate, and
$c_1=0$. We use the quarterly average zero-coupon yields of \citet{liu}
as assembled by FNS. Coverage varies by maturity, and the ten-year series
starts in \earliestLong{}.

We consider two predictions of the spread between the long yield and the
bill rate, following \citet{cs}. One concerns the average short rate over
the life of the bond relative to today's bill rate, and the other the
change in the yield on the same bond over the next quarter. We estimate
the slopes for the following pairs of dependent variables and
regressors, with an intercept in each regression,
\begin{equation}
\begin{array}{ll}
\text{Dependent variable} & \text{Regressor}\\[3pt]
\displaystyle\frac1n\sum_{h=0}^{n-1} y_{t+h}-y_t &
 R_t(n)-y_t\\[7pt]
 R_{t+1}(n-1)-R_t(n) & [R_t(n)-y_t]/(n-1).
\end{array}
\label{eq:slopes}
\end{equation}
Maturities of 2, 3, 4, 8, 12, 20 and 40 quarters give fourteen slopes.
Their empirical counterparts replace model yields with observed yields.
The intercepts absorb the constant premia, so the regressions discipline
the variation in expected short rates and are silent about the average
compensation for maturity risk.

Matching these slopes is much weaker than matching yields date by date.
Two sequences of expected short rates can have the same covariance with
the spread and still differ widely in a particular quarter. We therefore
distinguish the model yield $R_t(n)$ from the observed yield
$R_t^{\mathrm{obs}}(n)$ and define the yield residual as
$R_t^{\mathrm{obs}}(n)-A_t(n)$. If the model captured the expectations of
the marginal investor exactly and the premium were constant, the
residual would equal $c_n$ at every date. Its movements in the data
reflect changes in risk compensation, errors in our reconstruction of
expectations, or both.

\subsection{Estimating the prior}\label{sec:criterion}

As in Section~\ref{sec:general}, $d_k$ denotes empirical statistic $k$ and
$g_k(\xi)$ its counterpart for an investor with prior $\xi$. We give the 29
statistics equal weights in equation~\eqref{eq:criterion} and choose the
prior that minimizes the mean squared discrepancy
\begin{equation}
 J(\xi)=\frac{1}{29}\sum_{k=1}^{29}\big[g_k(\xi)-d_k\big]^2.
 \label{eq:loss}
\end{equation}
The one-law prior has four free parameters and the two-law prior nine
(Appendix~\ref{app:initial}). Equal weights facilitate comparison with
FNS. They treat a difference of one in a regression slope like a
difference of one percentage point in a mean forecast error, and they
give the survey and the yield curve nearly the same total weight.
Section~\ref{sec:survey} varies the weight on each source.

The investor forecasts with the observations available at each date,
while the econometrician uses the whole sample to choose the prior. The
historical series in this paper are thus reconstructions of what a
particular type of investor would have expected. They are not
out-of-sample forecasts, which would require estimating the prior before
the forecast date.

\subsection{The one-law benchmark}\label{sec:benchmark}

With one law, forecasts can be computed directly. Conditional on the
parameters, the Kalman filter delivers the permanent component, and we
integrate over the parameters by quadrature.

We depart from FNS in the timing of learning. In their estimation of the
prior, investors update beliefs about the parameters once a year. In the
results they report at the estimated prior, investors update once a
quarter. In both cases learning about the parameters stops near the lower
bound. We let investors update every quarter throughout, including when
rates are close to zero, and we use the same initial density for states
and parameters (Appendix~\ref{app:initial}).

\tabresult{benchmark}{The one-law benchmark under common updating rules}
{The survey column averages fifteen squared discrepancies and the
yield column fourteen. The joint loss weights the columns by $15/29$
and $14/29$, respectively. The first row evaluates
the published prior under our updating conventions. Both rows use the
same forecast origins.}{}

The timing matters in the autumn of 1980. Under annual updating, beliefs
about the parameters stay at their third-quarter values. With the FNS
prior and our initial density, the investor then raises the expected
ten-year average by \annualMove{} basis points in the fourth quarter.
Allowing the investor to reconsider the parameters in that quarter
increases the revision to \quarterlyMove{} basis points.
Appendix~\ref{app:updating} separates the effects of the three changes.

Re-estimating the prior reduces the joint loss from \baseFit{} to
\oneFit{} and brings the revision to \oneMove{} basis points
(Tables~\ref{tab:benchmark} and~\ref{tab:updating}). The entire gain comes from the yield
regressions. The survey evidence alone favors the initial beliefs
estimated by FNS, a first indication that the one-law model has
difficulty accounting for both sources at once.

\subsection{The two-law world model}\label{sec:twolaw}

To evaluate the criterion in equation~\eqref{eq:loss} at a single prior,
we need the forecasts that an investor with that prior would have made at
every date. With one law this takes one pass of the Kalman filter for
each value of the parameters. With two laws the number of possible regime
histories doubles every quarter, and two histories that end in the same
regime can imply quite different estimates of the permanent rate. An
investor attributes more of a large surprise a year ago to the permanent
component if it occurred in a calm quarter than if it occurred in a
volatile one. The investor has to weigh all these histories while
learning the parameters that determine their relative probabilities.
Numerical integration can carry out this calculation for a given prior.
Estimation calls for repeating it across a nine-dimensional family of
priors.

We therefore build a two-law world model following Section~\ref{sec:wm}
(Figure~\ref{fig:world_model}). Here $Q$ outputs the investor's posterior over
the seven parameters in $\theta$, while $F$ maps a parameter draw $\theta$ to
the regime probabilities and the distribution of the permanent component
within each regime. Because equations~\eqref{eq:level} to~\eqref{eq:transitory} remain outside the
network, our setup keeps its structural meaning. By contrast, networks fitted
directly to asset returns \citep[see, for example,][]{chen} or to survey
forecasts cannot answer how expectations would have moved had investors
expected volatile spells to be shorter.

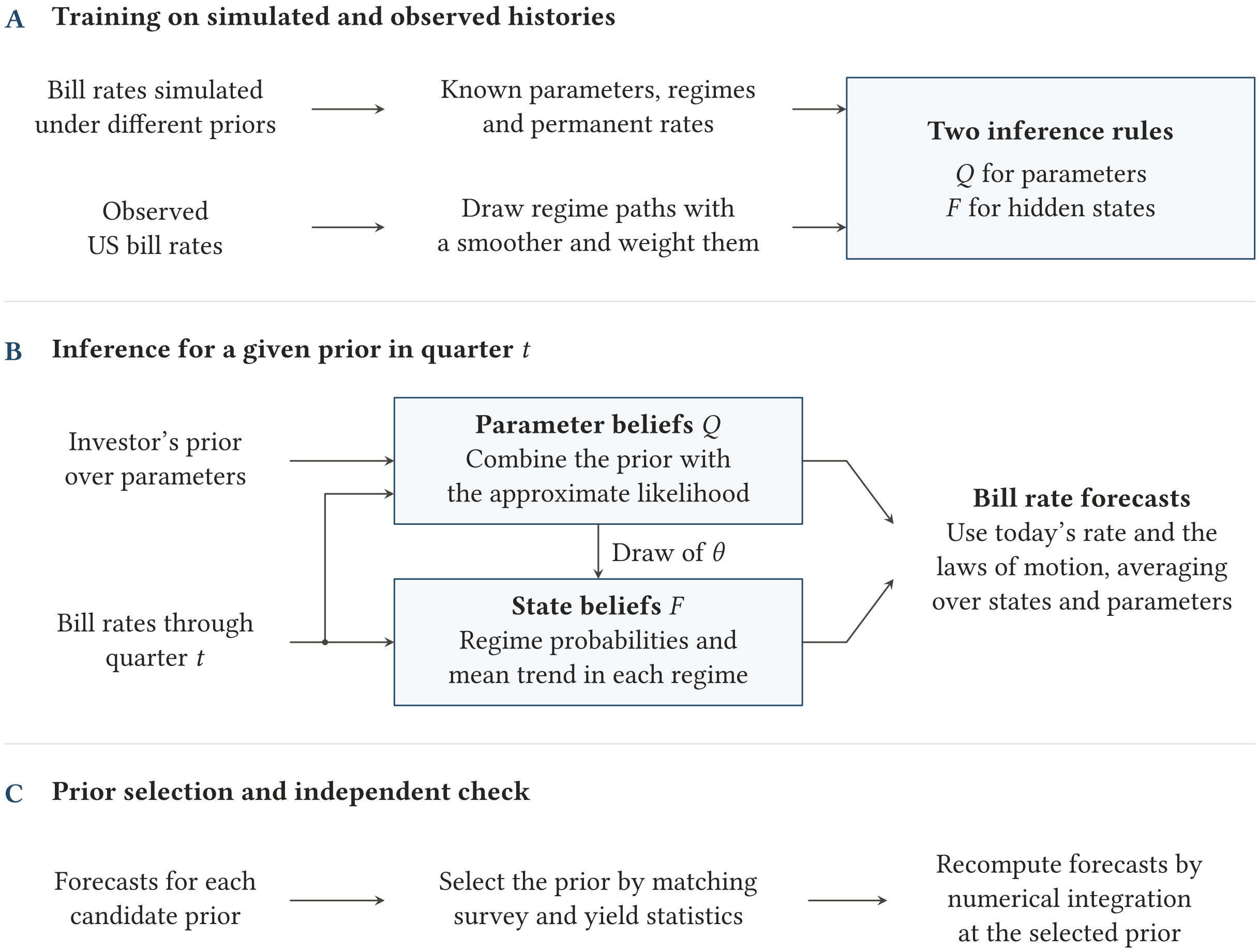
\plotresult{world_model}{Training and using the world model}{%
The shaded boxes show what the world model learns. In panel A, the
economic model supplies weights for possible explanations of US rates.
In panel B, the prior affects $F$ only through the parameter draw
$\theta$ from $Q$. Survey and yield statistics guide the choice of
training examples in panel A and the choice of prior in panel C.
The final check uses neither network.}

Forecasts follow from the laws of motion. For each parameter draw and
regime, next quarter's expected bill rate equals the estimated permanent
component plus today's deviation from it, multiplied by the persistence
coefficient in force next quarter. We average over current and future
regimes and over parameter draws. Longer horizons involve a sequence of
persistence coefficients (Appendix~\ref{app:wm}).

Training follows Section~\ref{sec:training}. On the US bill rates, an
explanation of the rates observed so far consists of parameter values and a
sequence of regimes. To propose regime sequences we use an auxiliary network,
the smoother, which reads the history backward from the forecast date. It
never sees later observations, and we discard it after training. We direct
part of this training toward priors that appear to fit the survey and yield
regressions well. The survey and yield data never enter an investor's
information set. The search then evaluates \switchingCalls{} candidate
priors and compares \switchingFinalists{} leading candidates, the finalists,
at higher precision.
Appendix~\ref{app:wm} states the training objective and summarizes the
procedure.

\section{Accuracy and computing time}\label{sec:validation}

Because the world model approximates Bayesian updating, we evaluate both its
accuracy and its computational cost before turning to the historical findings.
The one-law benchmark gives an exact testbed: Kalman filtering and quadrature
let us measure forecast errors and selection cost across 120 candidate priors.
With two laws, where an exact search was not attempted, we check the forecasts
at the selected prior against independent numerical integration and repeat the
entire estimation with a second world model trained from scratch. How numerical
integration would rank the remaining finalists of the two-law search remains
open.

\subsection{A case with a known answer}\label{sec:acc_one}

With one law the exact answer is available. Given the parameters, the
Kalman filter delivers the investor's beliefs, and the three parameters can
be integrated by quadrature (Section~\ref{sec:benchmark}).
We train a one-law version of the world model, let it choose a prior on
the survey and yield-curve statistics and only then compare the result
with the direct search of Section~\ref{sec:benchmark}. At the selected prior,
the root mean squared difference between the world model's forecasts and
the exact ones is
\gaussRms{} basis points across dates and horizons. Computed exactly, the loss is \gaussSelected{}, compared with \oneFit{} at the
prior found by direct search. The difference amounts to \gaussExcess\% of
the benchmark loss and reflects in part the wider range of priors covered
by the direct search, which includes priors whose density for the
share of permanent shocks peaks at zero (Appendix~\ref{app:numeric}).

Among the \gaussFinalists{} finalists of the search and \gaussPanel{}
additional priors, the exact calculation ranks the world model's choice first,
so the cost in equation~\eqref{eq:regret} is zero within this set. At
each of these priors the discrepancies in forecasts and revisions fall
within the limits in Table~\ref{tab:gaussian_accuracy}.

\subsection{The two-law case}\label{sec:acc_two}

For the two-law model, numerical integration propagates the density of the
hidden state and averages over the parameters with two independent sets
of draws. The median difference between the two resulting forecast
curves is \numGap{} basis points, and the two sets of draws imply
revisions of \bankRiseA{} and \bankRiseB{} basis points in the expected
ten-year average in 1980Q4. Both are well below the rise in the ten-year
yield, so the sign of the change in the yield residual is not in doubt
at this prior. Appendix~\ref{app:numeric} reports the full set of
numerical checks.

\tabresult{accuracy}{Accuracy of the world model at the selected two-law prior}
{Differences compare the world model with independent numerical integration
at the same prior, over 1961Q3--2019Q4. The first two rows pool dates
and horizons. The last two use a single value at each date. The units are
basis points (bp) for rates and percentage points (pp) for probabilities.}{}

Measured against this calculation, the world model has a root mean
squared error of \forecastError{} basis points across individual
forecasts and \tenError{} basis points for the ten-year average
(Table~\ref{tab:accuracy}). In 1980Q4 the two methods differ by
\eventError{} basis points on the revision of the ten-year average,
compared with the \gapFall{} basis points that separate the two
investors. Errors at individual dates can be considerably larger than
these averages, which is one reason to base all historical estimates on
numerical integration.

\ifnum\matchedHistory=1
We also trained a second world model with new random draws and twice as
much training in the final stage, and let it choose its own prior. Under
numerical integration this prior has a slightly lower loss than the first
(\repeatLoss{} compared with \twoFit{}), so the cost in
equation~\eqref{eq:regret} is 0.000034 on this set of two priors. The
second prior implies a revision of \repeatRise{} basis points in 1980Q4,
compared with \twoMove{}. The two
series of regime probabilities have a correlation of \repeatCorr{}. The
number of quarters classified as volatile is less stable, at
\repeatCount{} under the second prior and \volQuarters{} under the first, because the classification treats a
close call like a near certainty. Our main result on the revision in
1980Q4 does not depend on it.

The difference between the two losses is 0.65\% of the loss. This is
inside the 2\% that we require of two independent numerical calculations
at one prior, and above the 0.106\% by which the two calculations at the
first prior differ (Table~\ref{tab:integration}). The second prior may
thus fit slightly better. We keep the first prior for all results
reported below, and the two priors lead to the same reading of 1980Q4.
\else
\PackageError{paper}{Stored results refer to a different prior}{}
\fi
\subsection{Computing time}\label{sec:time}

Table~\ref{tab:timings} compares the time each method takes. With one law
the world model offers no advantage. A single pass of the Kalman filter
for each value of the parameters serves every prior, and the direct
search is faster even if we ignore the time needed for training. Its
\directCalls{} evaluations of the criterion compare with \gaussianCalls{}
for the one-law world model, so the two searches also differ in scope.

\tabresult{timings}{Time to estimate initial beliefs}
{Entries give elapsed time on a
workstation with an Intel Core
i9-14900K and an NVIDIA RTX 4080. The one-law direct search uses
one CPU thread and includes filtering and quadrature. Both world
models use one GPU. Training includes the preparation of simulated
examples and, for two laws, estimation of the smoother. We time a
single prior only for the two-law model. Numerical integration of one two-law prior uses
\timeWorkers{} CPU workers and includes the preliminary draws used
to construct the proposal distribution. For the trained world model
we report the median of \timeRepeats{} separate evaluations after it
has read the rate history. Full searches include the final comparison
of candidates and exclude the verification by numerical integration. We did not conduct
a direct search over two-law priors.}{}

With two laws, one evaluation of the criterion takes \timeDirect{} by
numerical integration and \timeSearch{} milliseconds with the world model at
the precision used in the search. Each evaluation produces forecasts at
all 234 dates and the 29 statistics. The world model uses \searchDraws{}
parameter draws per date during the search and two sets of \finalDraws{}
for each finalist, and numerical integration uses two samples of \bankSize{}
(Appendix~\ref{app:numeric}). The search makes \switchingCalls{}
evaluations and then compares \switchingFinalists{} finalists.
The whole search takes 32 minutes, an average of 46 milliseconds per
evaluation.

At \timeDirect{} each, that many evaluations by numerical integration would
take about 14,000 hours. The figure overstates the saving for three reasons.
The two timings differ in precision and in hardware. A direct search need
not use as many evaluations, and the one-law direct search used
\directCalls{}. Finally, a direct search could share calculations across priors.
One could, for instance, draw parameters once and reweight them for each
prior, since the likelihood does not depend on the prior. We have not timed
such a search. One case suggests that it is not straightforward. For the
survey-selected prior of Section~\ref{sec:survey}, a proposal distribution
fitted to preliminary draws left a smallest effective sample size of
\trialEss{} (Appendix~\ref{app:numeric}). That prior is an extreme one, and we
do not know how a common set of draws would fare across the search.

One comparison does not depend on these choices. Training and search
together take 4 hours and 52 minutes
(Table~\ref{tab:timings}), about the time of 14 evaluations by numerical
integration at the precision of our final results. Training is a one-time
cost. In Section~\ref{sec:survey} we use the same world model to select a
prior on the survey evidence alone.
\FloatBarrier

\section{Postwar beliefs and the yield curve}\label{sec:history}

We now compare what the one-law and two-law investors inferred over the postwar
period at their estimated priors. Every two-law series and statistic below is
computed by independent numerical integration at the selected prior, with the
world model set aside.

\subsection{Survey forecasts and the yield curve}\label{sec:fit}

Allowing for changes of regime improves the fit to both sources of
evidence (Table~\ref{tab:forecast_fit}). The joint loss falls from
\oneFit{} for the re-estimated one-law model to \twoFit{}, with
reductions of \surveyGain\% in the survey discrepancy and \slopeGain\% in
the yield-curve discrepancy. The world model had put the loss at the
selected prior at \wmFit{}, which is 0.000134 or 2.6\% below the value
obtained by numerical integration. The gap is larger for the yield slopes
alone, where the world model understates the loss by 12\%.

\tabresult{forecast_fit}{Survey forecasts and the yield curve}
{The prior of the one-law model is estimated separately. The last two rows hold the
two-law prior fixed. The joint criterion is the average squared difference
across the 29 statistics. Differences between the last two rows measure
the effect of approximating Bayesian inference.}{}

The two-law prior has five more free parameters, so part of this
improvement is to be expected. Its pattern is informative all the same.
Re-estimating the one-law prior improved the fit of the yield curve at
the expense of the survey. Changing what investors can learn about
improves both.

The largest gain concerns the response of forecasts to news. When
professional forecasters raise their predictions, subsequent rates tend
to exceed even the revised forecasts. At a horizon of two quarters, an
additional percentage point of upward revision in the SPF predicts a
further \revisionData{} percentage points of error in the same direction.
The one-law investor leaves far too much of the error predictable, with a
slope of \revisionOne{}. The two-law slope matches the survey estimate at this
horizon and, at one and three quarters, comes much closer to it than the
one-law slope (Figure~\ref{fig:revisions}).

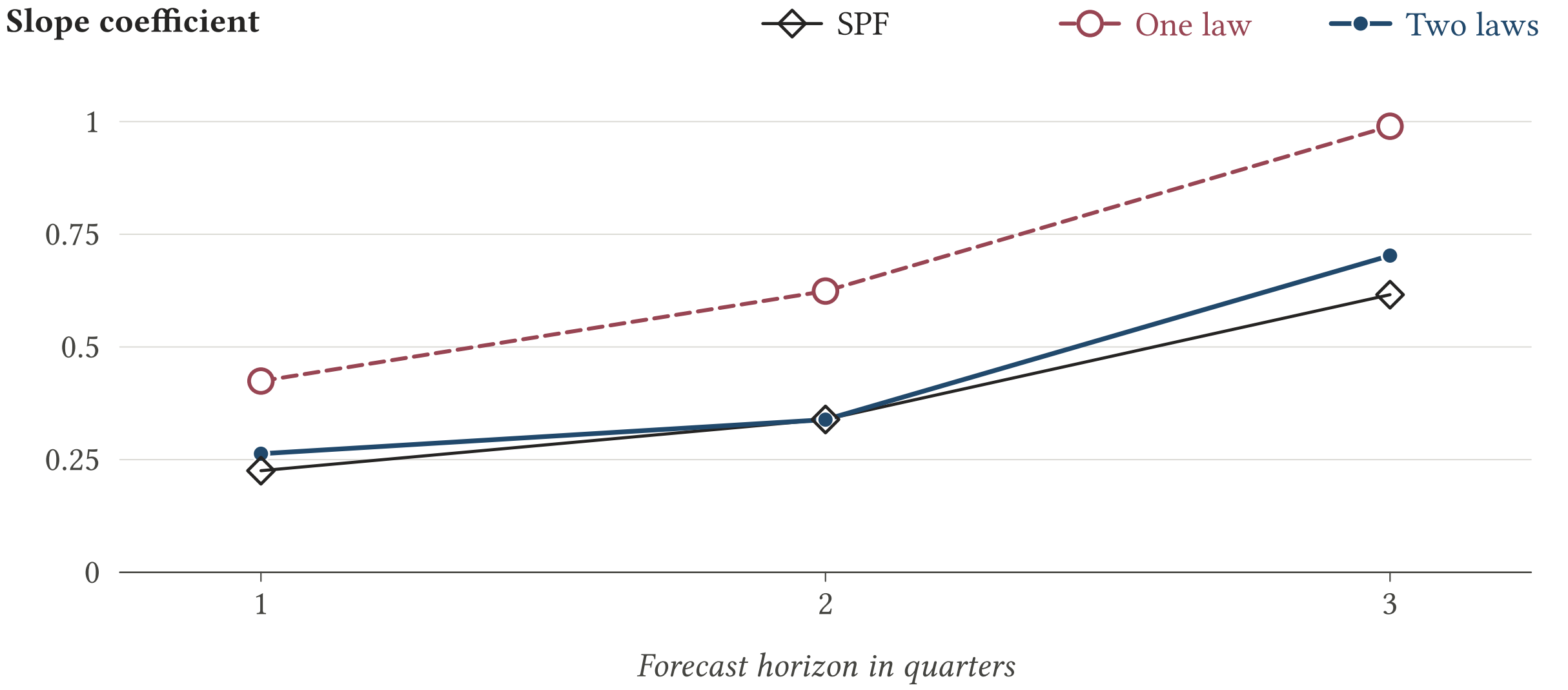
\plotresult{revisions}{Forecast errors and revisions by horizon}{%
Each point gives the slope from a regression of the forecast error on
the most recent revision to the forecast for the same realization.
Diamonds use the mean forecast from the Survey of Professional Forecasters.
Open and solid circles show the one-law and two-law estimates, respectively.}

A positive slope is often read as evidence that forecasters underreact.
Both of our investors update by Bayes' rule, and both generate positive
slopes. The size of the slope reflects how persistent the investor takes
the news to be compared with how persistent it turned out to be in this
particular sample. By the standard of the survey, the one-law investor
revises near-term forecasts too sluggishly. The two-law investor leaves
less of the error predictable at every horizon, even though this investor
is the slower of the two to revise the long run in episodes such as 1980.

\tabresult{contributions}{Sources of the improvement in fit}
{The middle columns sum squared discrepancies within each family, before
division by the total number of statistics. The last column divides the
reduction for each family by the reduction over all families. A negative
entry indicates a deterioration. Calculations hold both fitted priors
fixed.}{}

The three revision slopes account for \revisionGain\% of the total
improvement (Table~\ref{tab:contributions}). If we drop them from the
calculation and leave both priors unchanged, the loss on the remaining
statistics still falls by \otherGain\%. The fourteen yield-curve slopes account
for 46.0\% of the total improvement. Mean forecast errors are the
exception. SPF forecasts exceeded subsequent rates on average. At four
quarters the mean error, defined as the realization less the forecast, is
$\biasData$ percentage points in the data, $\biasOne$ under one law and
$\biasTwo$ under two, so the two-law model explains less of the bias. The slopes of realizations on forecasts barely change
across models. Table~\ref{tab:moments} in Appendix~\ref{app:all} reports all the estimates.

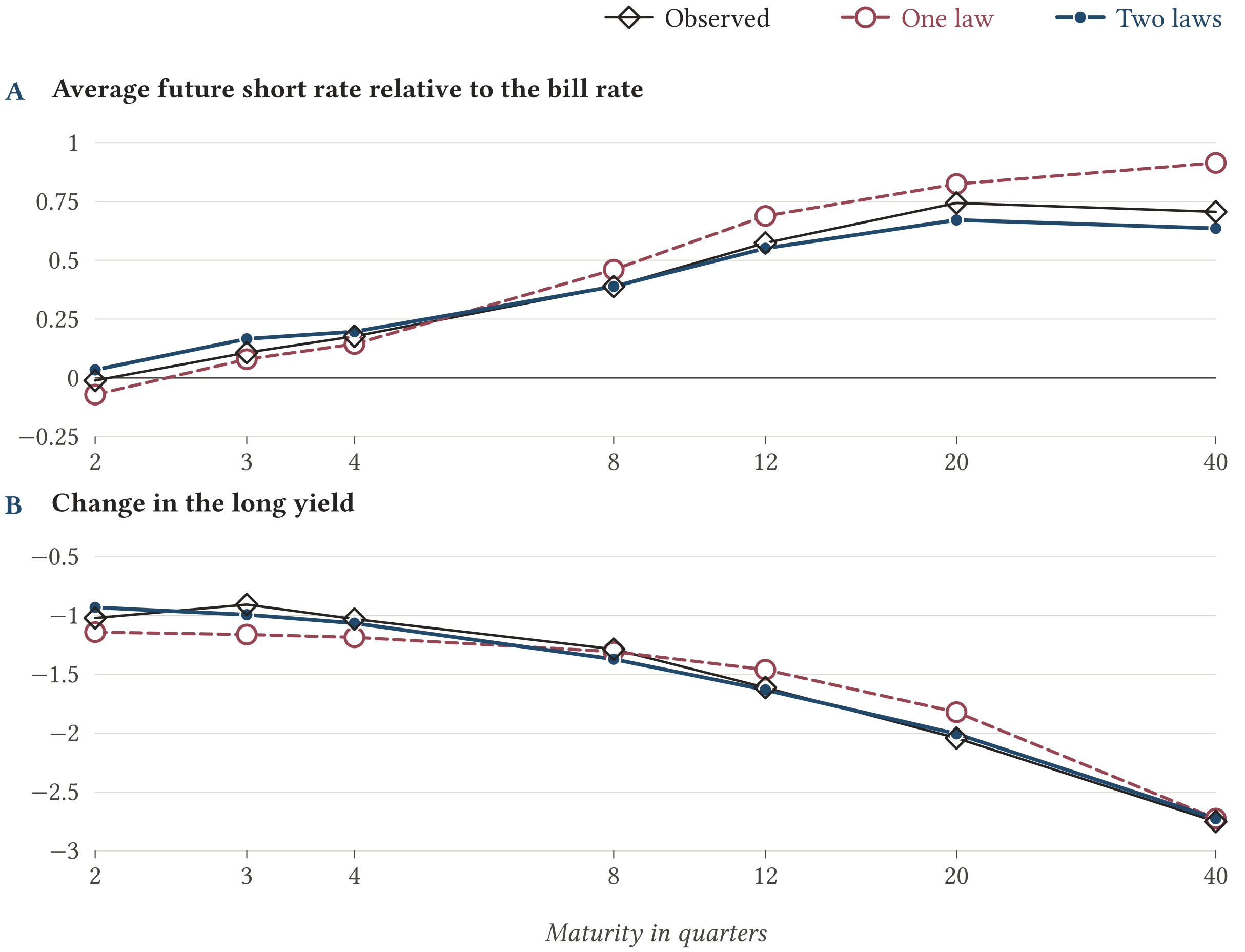
\plotresult{slope_moments}{Predictions of the slope of the yield curve}{%
Maturities are on a logarithmic scale. Diamonds show estimates from
observed yields. Open circles and solid circles show the one-law and
two-law estimates. Panel A regresses the realized average short rate
less the current bill rate on the yield spread. In panel B the dependent
variable is the change in yield as the bond ages by one quarter.
The regressor is the initial spread divided by the number of quarters
remaining to maturity at the next date.}

Figure~\ref{fig:slope_moments} turns to the yield curve. At long
maturities a steeper curve predicts a larger rise in the average short
rate, with a slope below the value of one implied by the expectations
hypothesis. The one-law model overstates this slope at maturities of two
years and longer. A steeper curve also predicts a decline in the yield
on the same bond over the following quarter, the opposite of what the
expectations hypothesis implies. Both models reproduce the negative
sign. In this second regression the two-law model comes closer to the data
at every maturity except
two years, where the one-law model is closer, and ten years, where the two
coincide.

At ten years the two models give the same slope in the second regression,
$\longSlopeTwo$ compared with $\longSlopeData$ in the data. Their
expectations in 1980Q4 nevertheless differ by \gapFall{} basis points.
The regression averages over the sample and places little restriction on
what investors expected in any one quarter.

\subsection{News about the long run}\label{sec:news}

The estimated prior tells the two-law investor to expect two quite
different kinds of temporary movement. The distributions of persistence
are centered at \calmRho{} in the calm regime and at \volatileRho{} in the
volatile one, and the innovation variance is on average \varianceRatio{}
times as large in the volatile regime, the upper end of the range we allow
(Section~\ref{sec:quiet}). In calm periods, deviations from the
long-run level build up slowly and take years to fade. In volatile periods
they are large and fade within a few quarters.

The investor can therefore make sense of a sequence of high short rates
without concluding that the long-run level has moved. If rates jump and
quickly reverse, the episode looks like a burst of volatility. If they
stay high and move little, it looks like a persistent deviation in a calm
period, which raises expected rates for several years with only a modest
revision of the permanent component. The one-law investor has a single
estimate of persistence to cover both cases and assigns more of a large
surprise to the permanent component.

What matters for these inferences is the size of permanent shocks
relative to temporary ones. FNS report that allowing for a random walk in
volatility yields results similar to their baseline. Doubling the
variances of both shocks leaves the share $q/(q+v_j)$ from
Section~\ref{sec:investor} unchanged, so a common change in volatility need
not alter how investors divide a surprise between the two components. In
our two-law model the variance of permanent shocks is the same in both
regimes and the variance of temporary shocks is not. A volatile period
therefore makes any given surprise less informative about the long run.
Persistence also changes with the regime, and our estimates do not
separate the contributions of the two.
\subsection{The rise in short rates}\label{sec:rise}

Figure~\ref{fig:regime_history} shows the probability that an investor
with the selected prior would have assigned to the volatile regime as the
data arrived. Shading marks quarters in which the investor considers it
more likely than the calm regime, and Table~\ref{tab:volatile_spells} lists
these spells. A historian dating changes in policy
with the full record could reach different conclusions about particular
quarters.

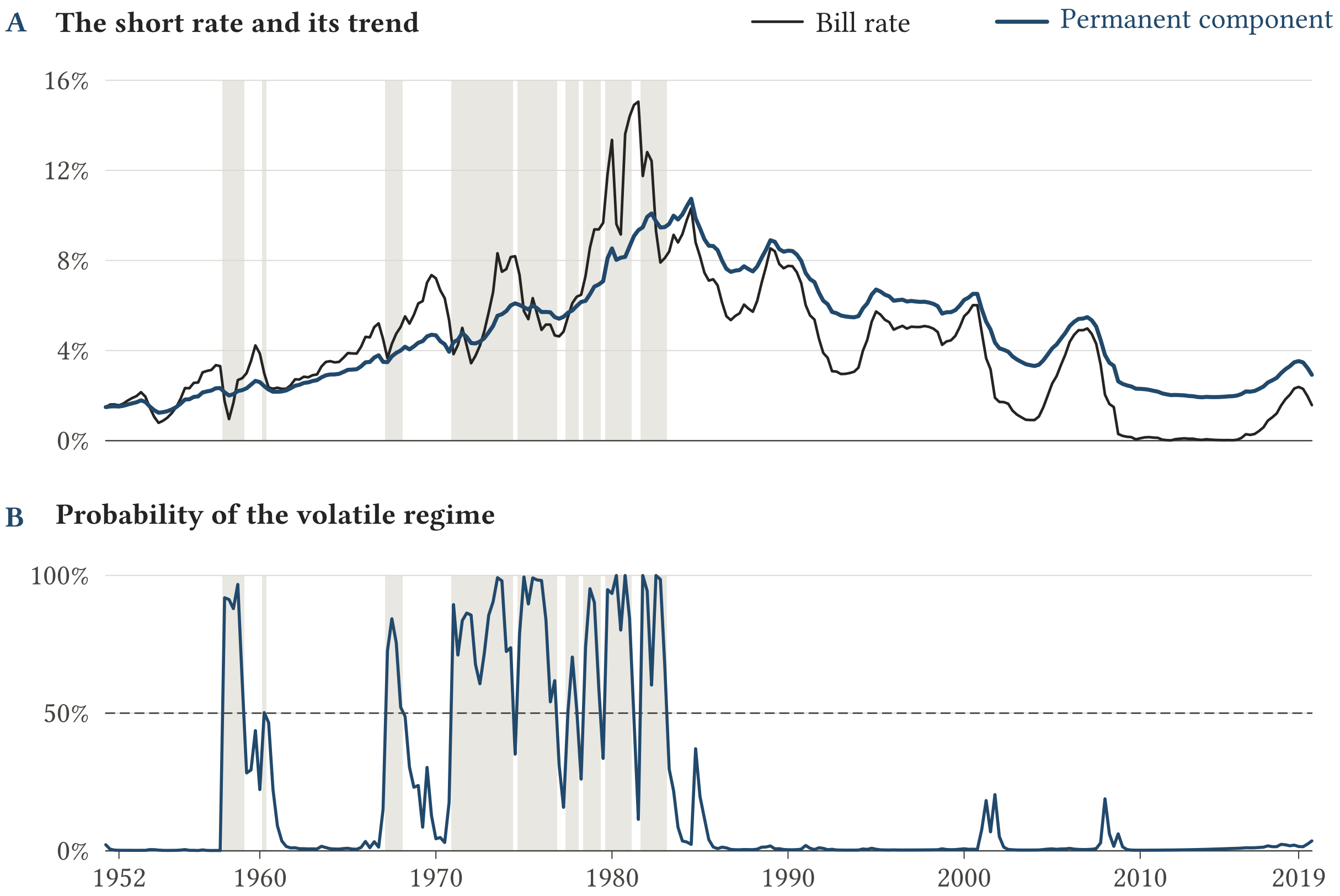
\plotresult{regime_history}{The short rate and the probability of the volatile regime}{%
Panel A shows the observed bill rate and the two-law investor's estimate
of the permanent component. Panel B shows the probability assigned to
the volatile regime given rates through each date. Shading marks
quarters in which this probability exceeds one half.}

The investor has experience of volatile periods well before 1979.
Episodes in the late 1950s and late 1960s are followed by much longer
spells in the 1970s, and the investor frequently revises the assessment of the
current regime during that decade. The estimated permanent component
nevertheless rises substantially. An investor who allows for large
temporary disturbances can still learn that the average level of nominal
rates has gone up.

The increase in rates in 1973 and the reversal that followed offer a
smaller version of what happened in 1980. At the end of 1973 the ten-year
average projected by the one-law investor exceeded that of the two-law
investor by \earlyGap{} basis points. Two years later rates had come
down and the ordering had reversed.

\subsection{The Volcker tightening of 1980}\label{sec:volcker}

Table~\ref{tab:event} and Figure~\ref{fig:volcker} return to the last quarter
of 1980. The two
investors enter it with nearly identical expectations and different views
of the recent past. The bill rate had spiked at the beginning of the
year and dropped sharply in the second quarter. The two-law investor had
read these swings as a volatile period and in 1980Q3 still assigned a
probability of \probEarly\% to that regime. When the bill rate jumped by \billMove{} basis points, this investor became virtually certain
of being in the volatile regime and treated the increase as one more
large temporary movement. The one-law investor, who has no such
interpretation available, raised the permanent component by
\levelOneMove{} basis points.

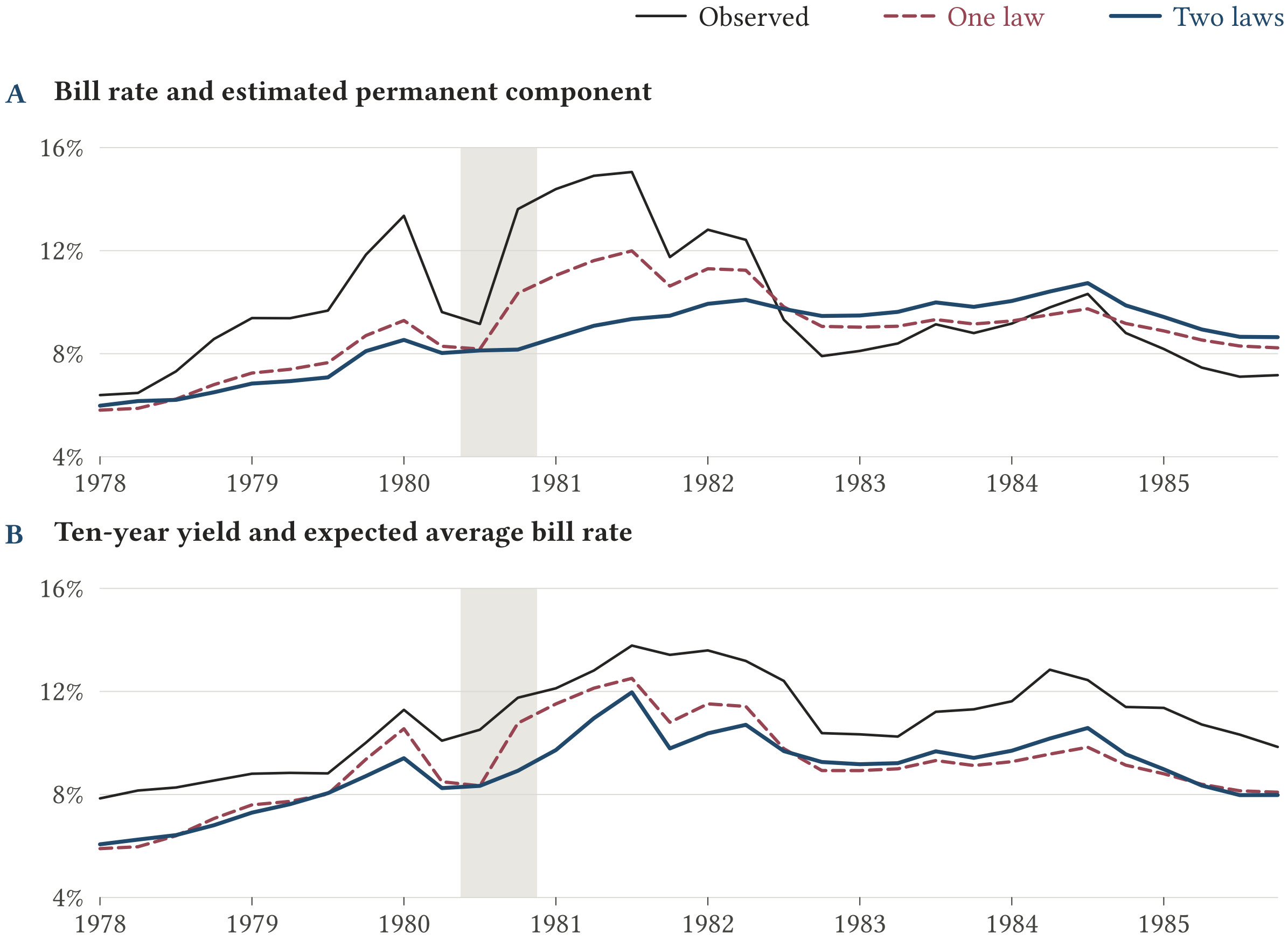
\plotresult{volcker}{Short rates and ten-year yields, 1978--1985}{%
Panel A shows the three-month Treasury bill rate and each investor's
estimate of its permanent component. Panel B shows the ten-year
zero-coupon yield and the expected average bill rate over forty quarters.
The shaded interval covers 1980Q3 and 1980Q4. Both investors observe
rates through the quarter shown. Initial beliefs are estimated using
the full sample.}

\tabresult{event}{The repricing of short and long rates in 1980}
{Levels are annual percentage rates. Changes in basis points use
unrounded levels. At each date the forty-quarter average includes the current
bill rate and the next 39 forecasts. Its change compares two rolling
windows. The yield residual subtracts that average from the
observed ten-year yield.}{}

The two-law investor leaves the permanent component almost unchanged and
still expects the bill rate to average \twoMove{} basis points more over
the coming decade. An investor who rolls over bills earns the higher rate
on the first one and expects part of the increase to persist through
several rollovers. The change in expected short rates that is relevant
for a ten-year bond is thus considerably larger than the change in the
long-run forecast.

The \bondMove{} basis point rise in the ten-year yield can then be read in
two ways. Under one law, expected short rates rose by \oneMove{} basis
points, and the residual had to fall by \wedgeOneMove{} for the yield to
rise by as little as it did. Read as a term premium, this says that
investors accepted much less compensation for holding long bonds just as
interest rates became more volatile. Under two laws, expected short rates
account for about half of the rise in the yield, and the residual
increases by \wedgeTwoMove{} basis points, the direction we would expect if
bondholders ask to be paid for bearing more interest rate risk. Neither decomposition measures
the premium directly. Both rest on model expectations, and both imply
movements in the residual that a constant premium would rule out. The
direction of the movement, however, is what an economist would report as
the finding, and it depends on whether investors are allowed to consider
a change of regime.

\ifnum\eventRank=1 The disagreement in 1980Q4 is the largest in the
sample.\else The disagreement in 1980Q4 ranks \eventRank{} in the
sample.\fi{} In most quarters the choice of model matters much less, and
the median absolute difference between the two ten-year averages is
\minorGap{} basis points. The largest gaps cluster between 1980 and early
1982. At later dates the two-law average is often the higher of the two, by
75 basis points in 1984Q3 and by 67 at the end of the sample
(Figure~\ref{fig:long_run} and Table~\ref{tab:dates}).

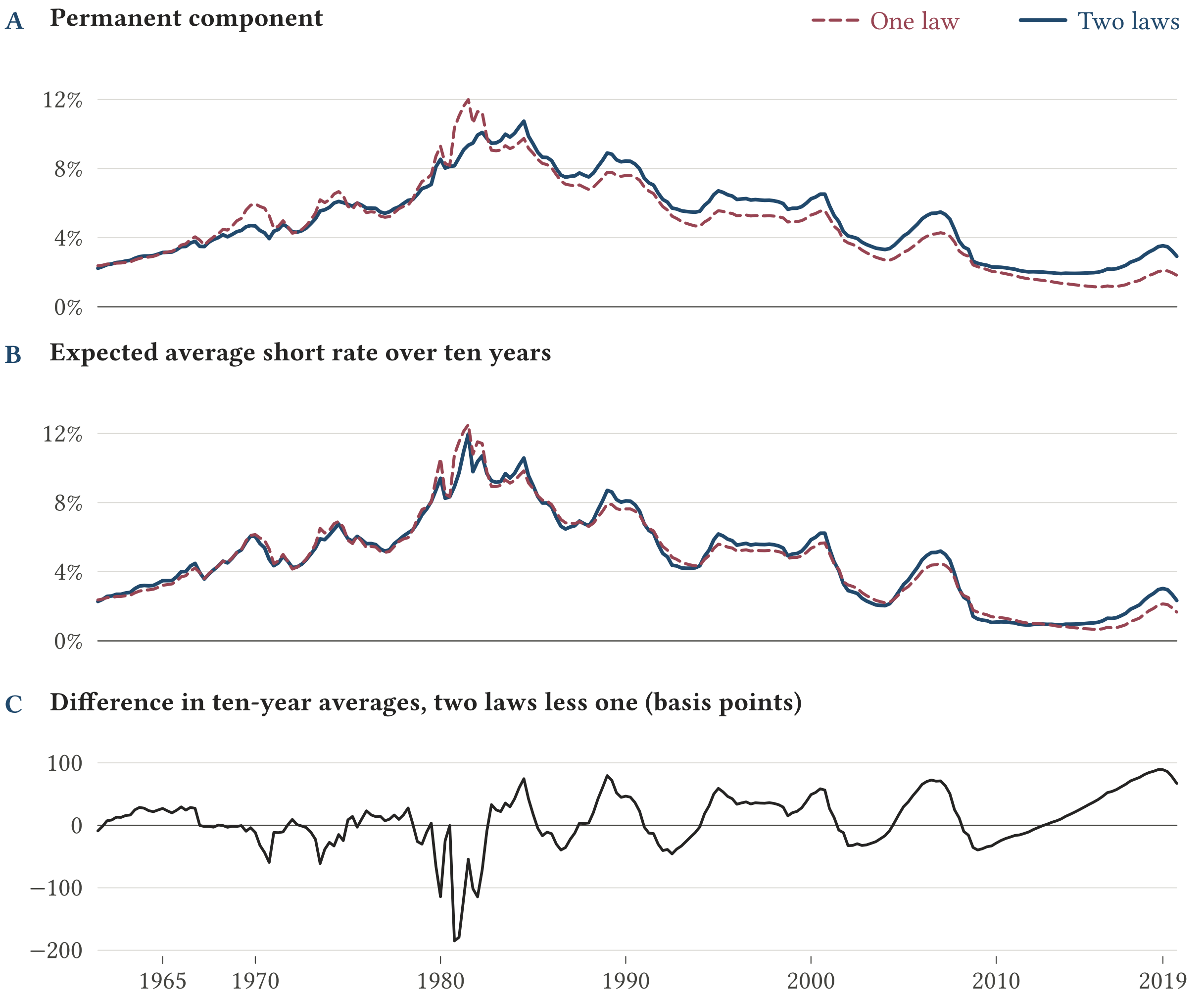
\plotresult{long_run}{Estimates of the permanent component and the ten-year average bill rate}{%
Panel A plots posterior means of the permanent nominal component.
Panel B plots expected average bill rates over the current and next
39 quarters. Panel C subtracts the one-law forecast in panel B from
the two-law forecast.}

The two-law investor does come to expect high rates once they last. By
1981Q3 the bill rate averages \billPeak\%, it has moved little for three
quarters, and the probability of the volatile regime is down to
\probPeak\%. High rates now look like a persistent deviation. The two
estimates of the permanent component are still \peakTrendGap{} basis
points apart, but the difference between expected ten-year averages has
narrowed to \peakAvgGap{} basis points. By 1982Q4 rates have dropped, the
two-law investor again assigns a high probability (\probVol\%) to the
volatile regime, and it is now the two-law investor who expects the
higher average, by \gapLater{} basis points. Allowing for changes of
regime slows the first response of long-horizon expectations to a large
movement in rates, in either direction. It does not hold them down for long.
Between 1980Q4 and 1981Q3 the two-law ten-year average rises by about 305
basis points and the one-law average by about 174 (Table~\ref{tab:dates}).

\subsection{How the assumed model shapes the inferred history}
\label{sec:misspecification}

A natural test is whether an economist who assumes a single law would detect
that investors thought otherwise. We answer this with an experiment in which we know what investors
believed. We keep the US history of bill rates and suppose that the
two-law investor, with the prior selected above, supplied the forecasts
recorded in surveys and priced the bonds. We construct the 29 statistics
from this investor's forecasts, retaining the dates and maturities
available in the data and adding no survey noise. We then give the
statistics and the bill rates to a one-law econometrician, who
re-estimates all four parameters of the prior.

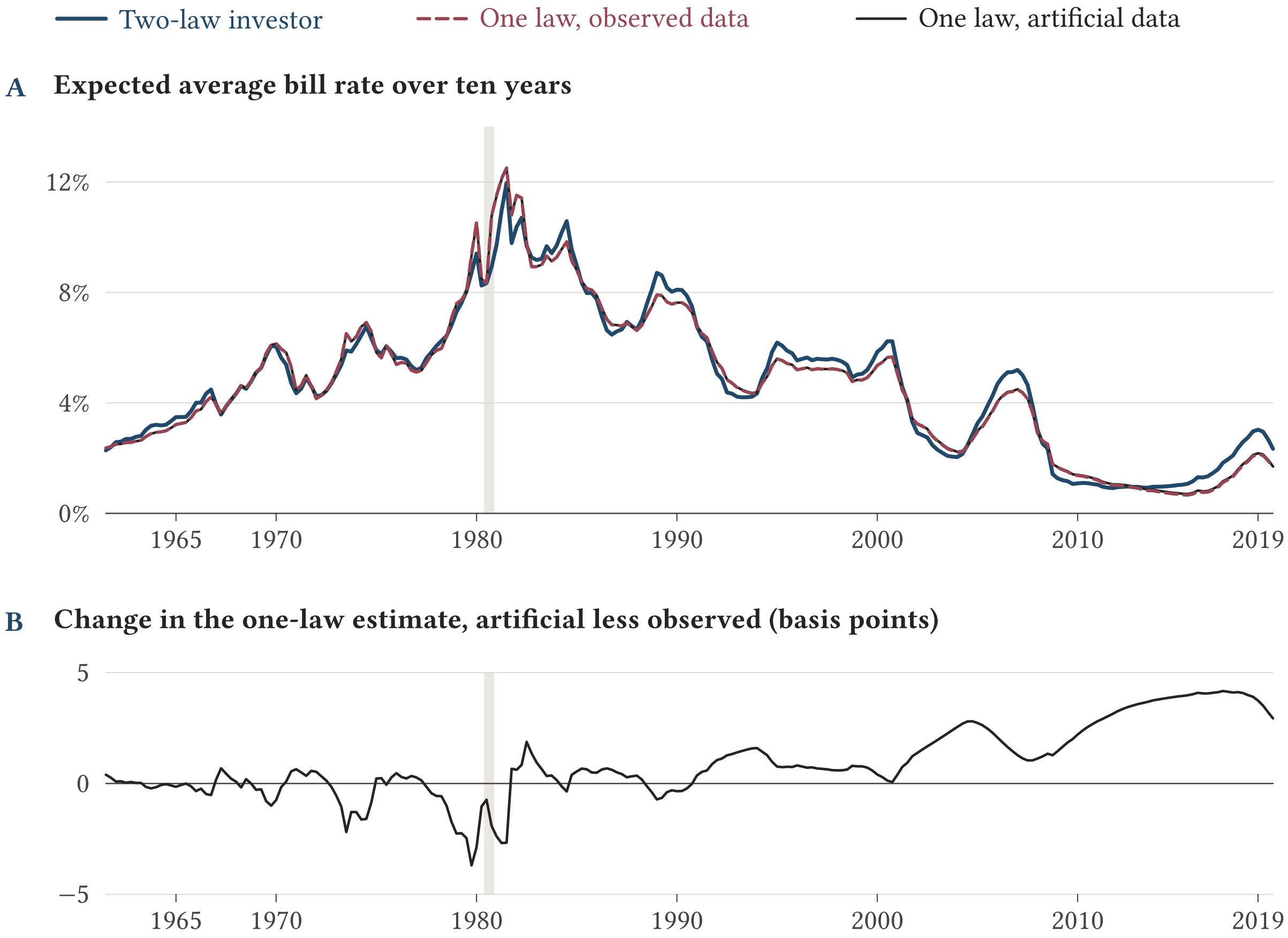
\plotresult{misspecification}{What a one-law econometrician infers from a two-law investor}{%
Panel A shows the expected average bill rate over the current and next
39 quarters. The one-law estimates use either the observed statistics
or those generated by the two-law investor. The two one-law series
nearly coincide. Panel B subtracts the one-law estimate based on
observed statistics from the one based on the investor's statistics.
Shading marks 1980Q3 and 1980Q4.}

In 1980Q3 the econometrician recovers the investor's ten-year average to
within \refitStartGap{} basis points. One quarter later the investor
has raised the permanent component by \levelTwoMove{} basis points and the
ten-year average by \twoMove{}. The econometrician attributes to the same
investor increases of \refitTrendMove{} and \refitMove{} basis points.
These are essentially the numbers obtained from the actual surveys and
bond yields.

The same holds over the rest of the sample
(Figure~\ref{fig:misspecification}). Across \refitDates{} quarters, the
one-law estimate of the ten-year average based on the artificial
statistics differs from the estimate based on the observed ones by a root
mean square of \refitDataGap{} basis points. It differs from the
investor who generated the statistics by \refitInvestorGap{} basis
points. The one-law econometrician would have some warning, since the
fitted model leaves a loss of \refitLoss{} where the two-law investor
reproduces the statistics exactly. The loss does not reveal which
episodes the reconstruction gets wrong.

Part of this outcome is built in. The two-law investor's statistics are
close to those in the data, so a one-law prior fitted to either set is nearly
the same. The prior fitted to the actual data already has a loss of about
0.0175 on the artificial statistics. Re-estimation reaches \refitLoss{} and
so changes the fit very little.

The experiment takes the two-law investor as given and cannot tell us
what actual investors believed. It does show that the one-law reading of
1980 would emerge even if investors did not hold it. Re-estimating the
prior changes how a one-law investor learns and still leaves out the
explanation that the two-law investor relied on.

\subsection{The decline in nominal rates}\label{sec:decline}

After \lastVol{} the volatile regime never again receives a probability
above one half, but the two investors do not come to agree. The investors enter
the period of declining rates with different estimates of the permanent
component and different views of how long a deviation lasts in ordinary
times. By 1984Q3 the two-law estimate of the permanent component exceeds
its one-law counterpart by \laterLevel{} basis points. An investor who
believes that deviations are long-lived can see rates decline for years
and still hold a relatively high estimate of their long-run level. Both
investors eventually conclude that the permanent rate has declined a
great deal. At the
end of 2019 the ten-year averages are \finalOne\% under one law and
\finalTwo\% under two (Table~\ref{tab:dates}).

FNS compare what agents thought at a given date with what they would
infer about the same date with the full sample. We hold the information
date fixed and vary the model. The two comparisons are complementary, and
ours shows how sensitive the contemporaneous assessment is to the law
investors have in mind.
\subsection{Limits of the two-law model}\label{sec:quiet}

Several features of the estimation limit what we can conclude. The fit is
measured on the statistics used to choose the prior, and we do not
compute standard errors for the comparison. The prior mean of the variance ratio
lies at the upper end of the range we allow, so we attach no significance
to its exact value. The other eight parameters of the prior lie inside their
ranges (Table~\ref{tab:selected_prior}). We have computed the revision in 1980Q4 directly at
two priors that fit about equally well, and we have not traced its range
over all such priors. Finally, SPF forecasts of the bill rate begin in
\surveyStart{}, so our survey evidence contains no direct reading of
expectations in the autumn of 1980.

The clearest failure of the model itself concerns the years of near-zero
rates. We compare all windows of sixteen consecutive quarterly changes in
the bill rate (Figure~\ref{fig:fluctuations}). The most turbulent,
\peakPeriod{}, accounts for \peakShare\% of the sum of squared quarterly
changes in the sample. In the quietest, \quietPeriod{}, the root mean
square change is only \quietActual{} basis points.

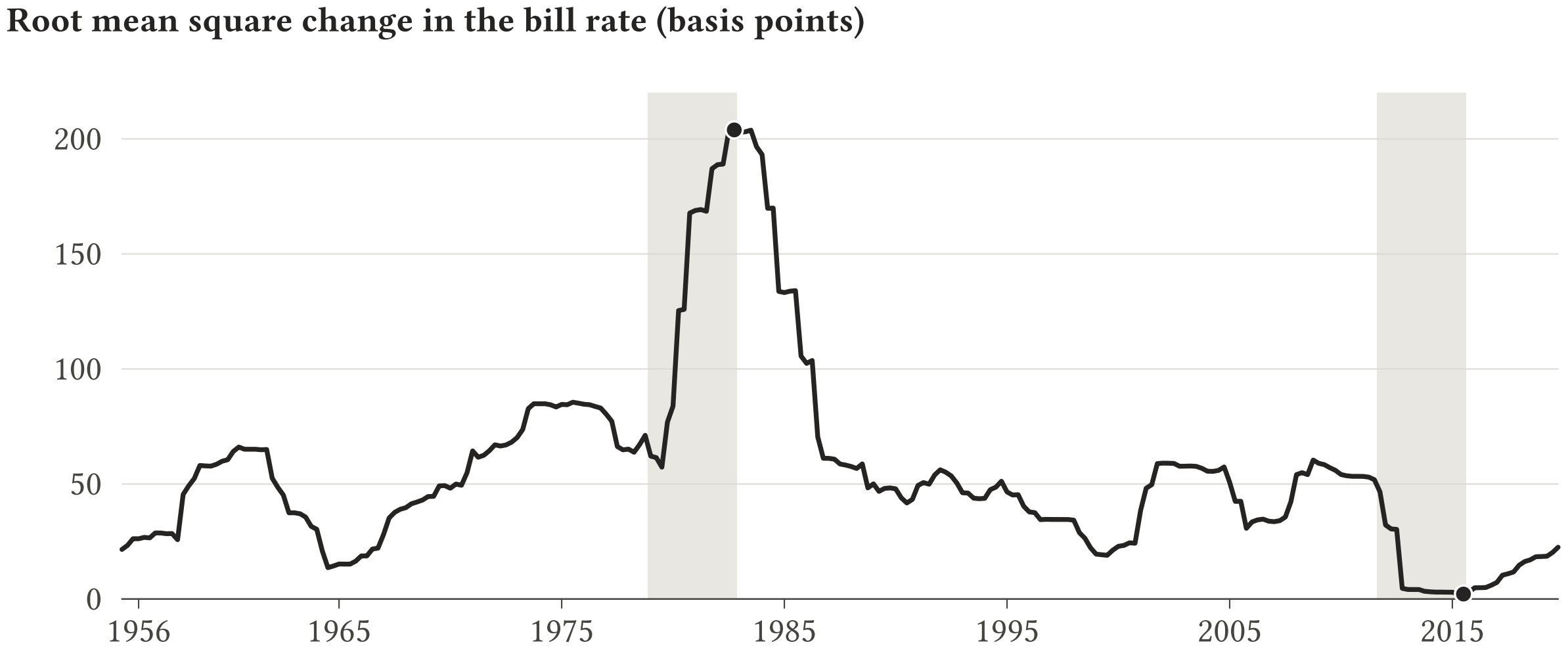
\plotresult{fluctuations}{Quarterly changes in the bill rate over rolling four-year intervals}{%
Each point gives the root mean square of sixteen quarterly changes
ending in the indicated quarter. Shading marks the intervals with
the largest and smallest values, \peakPeriod{} (\peakActual{} basis
points) and \quietPeriod{} (\quietActual{} basis points), respectively.
Dots mark the end of each interval.}

\ifnum\matchedHistory=1
To see whether the investor would have expected such episodes, we simulate
\simCount{} histories of the same length as the US sample and locate the
most turbulent and the quietest interval in each. We weight each draw of
the parameters by the density it assigns to the first observation, as in
Appendix~\ref{app:initial}. A turbulent interval as dominant as the one in
the data has a probability of \peakFraction\%. The quiet years are much
harder to explain. The median across histories of the smallest root mean
square change is \quietSim{} basis points, and
\ifnum\quietCount=0 no simulated history contains a spell as quiet as
the one observed.\else only \quietCount{} histories contain a spell as
quiet as the one observed.\fi{} The prior was estimated on the same US
history, so the comparison is a diagnostic of the fitted model and not a
formal test.
\else
\PackageError{paper}{Stored results refer to a different prior}{}
\fi

The failure has an economic interpretation. Permanent shocks have the
same variance in both regimes, so even a calm period should see some
movement in rates. An investor who understood that the short rate was
constrained at the effective lower bound could have expected little
movement in the observed rate while still being uncertain about its
unconstrained level. A third and unusually quiet regime would fit the
same observations with a different interpretation, and the fact that
rates barely moved does not discriminate between the two. The estimates
for the lower-bound years should be read with corresponding caution.
\FloatBarrier

\section{Survey forecasts and long-horizon expectations}\label{sec:survey}

Survey forecasts measure expectations directly, yet they usually cover short
horizons. A common empirical strategy estimates a model of belief formation on
survey data alone, extrapolates expectations to long maturities, and reads the
remaining gap in bond yields as a term premium. Because our world model learns beliefs rather than a single objective, we can
test this strategy directly. We reuse the trained network of
Section~\ref{sec:twolaw} without retraining, repeat only the search on survey
moments, and recompute the resulting forecasts by numerical integration.

\subsection{The information in a short forecast}

Over the four quarters covered by the SPF, a persistent deviation of the
bill rate from its permanent component looks much like a change in that
component. Of the forty rates that enter a ten-year yield, one is known
and four fall within the survey horizon. The other thirty-five have to be
inferred.

The last quarter of 1980 illustrates the difficulty
(Figure~\ref{fig:inference}). Both investors expect the bill rate to
fall, and the two-law investor expects a sharper decline at first and a
lower rate even ten years out. The expected averages over ten years are
\oneEnd\% under one law and \twoEnd\% under two. Writing superscripts $(1)$
and $(2)$ for the one-law and two-law forecasts and noting that
$f_t^{(1)}(0)=f_t^{(2)}(0)=y_t$, the gap between their forty-quarter averages
decomposes cleanly across horizons as
\begin{equation}
 A_t^{(1)}(40)-A_t^{(2)}(40)=
 \frac{1}{40}\sum_{h=1}^{4}\big[f_t^{(1)}(h)-f_t^{(2)}(h)\big]
 +\frac{1}{40}\sum_{h=5}^{39}\big[f_t^{(1)}(h)-f_t^{(2)}(h)\big].
 \label{eq:horizon_decomp}
\end{equation}
Of the \gapFall{} basis points on the left-hand side, \gapSurvey{} come from
the first four forecasts and \gapBeyond{} from the remaining thirty-five. The
first four forecasts thus account for about a tenth of the gap. They do differ, by about 190 basis points on
average, so a survey taken in that quarter would have told the two investors
apart. It would have said little about the other nine tenths of the gap.

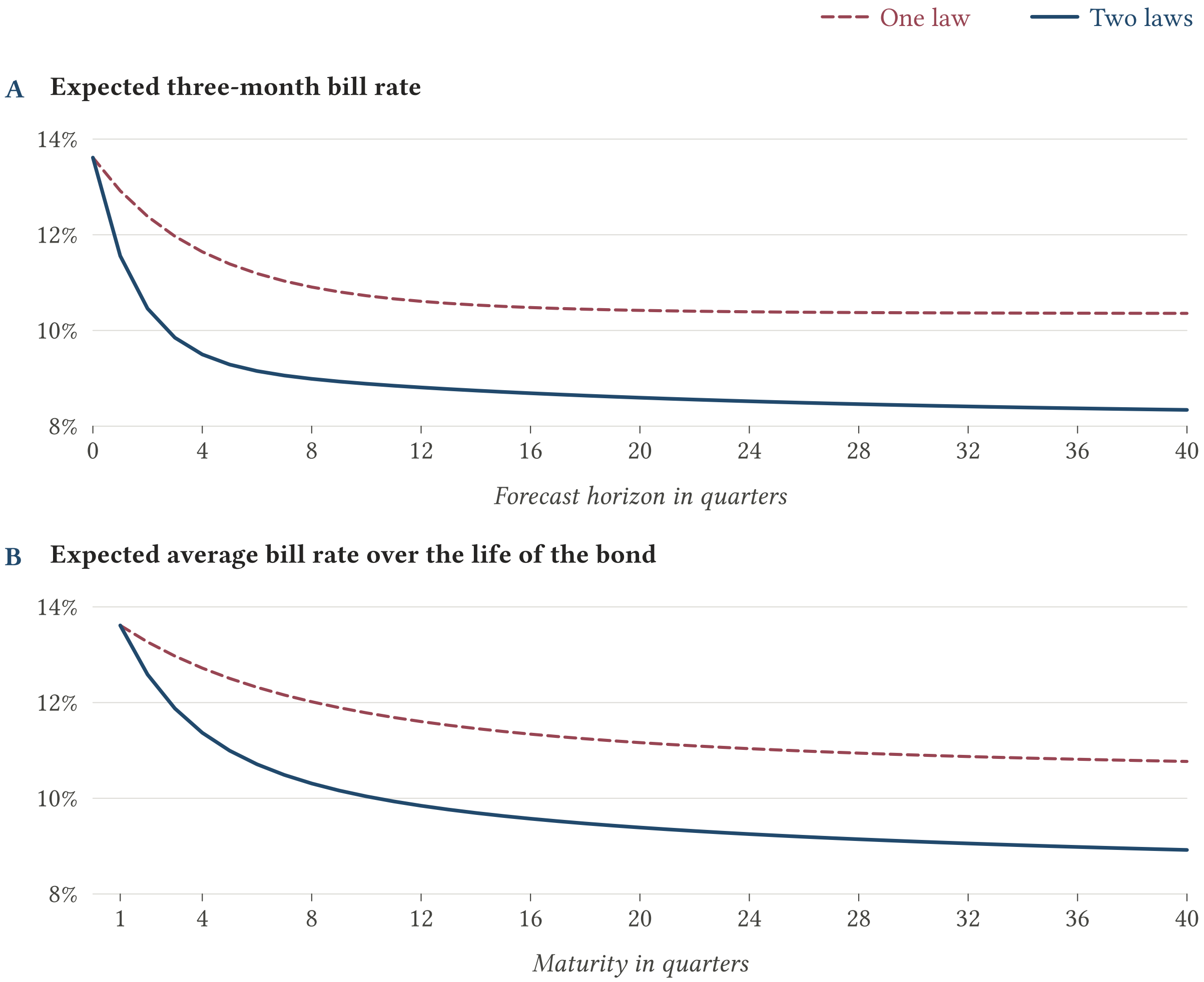
\plotresult{inference}{The term structure of short-rate expectations in 1980Q4}{%
Panel A shows the current bill rate and the forecasts at each horizon.
Panel B averages the rates in panel A over the life of a bond, including
the current rate and the next 39 forecasts at ten years. All rates are
annualized. The SPF series starts in \surveyStart{}. We use the survey
horizons without attributing either forecast to respondents.}

\subsection{What the yield regressions add}\label{sec:selection}

To measure the contribution of the yield curve, write $J_S(\xi)$ for the
mean squared discrepancy on the survey statistics and $J_Y(\xi)$ for its
counterpart on the yield slopes. For a weight $\lambda$ between zero and
one, consider
\begin{equation}
 J_\lambda(\xi)=\lambda J_S(\xi)+(1-\lambda)J_Y(\xi).
 \label{eq:weights}
\end{equation}
Our joint criterion sets $\lambda=15/29$. The one-law model faces a
trade-off along this dimension. The prior published by FNS fits the
survey more closely and the re-estimated prior fits the yield regressions
better, and we would choose the former only at survey weights above
\surveyCutoff{}. The two-law prior selected on the joint criterion fits
both sets of statistics better than either one-law prior and is preferred
to them at any weight.

We now select a two-law prior on the survey alone, setting $\lambda=1$
and holding the trained world model fixed. The yield regressions played a
part in choosing which priors received more attention in training, but
they no longer enter the ranking. As before, we recompute the forecasts
at the selected prior by numerical integration. We report no further check
of this selection.

\tabresult{survey_selection}{Survey fit, yield slopes and the revision in 1980Q4}
{Both columns use the two-law model. Joint selection gives equal
weight to all 29 statistics. SPF selection uses the 15 survey statistics.
The first two rows report mean squared discrepancies within each group.
The last two rows give changes from 1980Q3 to 1980Q4 in basis points.
The expected average includes the current bill rate and the next
39 quarterly forecasts. The residual is the observed ten-year yield
less this average.}{}

The survey loss falls by \surveyDrop\%, and the loss on the yield slopes
rises to nearly \slopeMultiple{} times its value under joint selection
(Table~\ref{tab:survey_selection}). The failure is visible in the most
basic prediction of the yield curve. In the data, a ten-year spread wider
by one percentage point predicts an increase of \spreadData{} percentage
points in the average short rate over the life of the bond relative to
the current bill rate. The slope is \spreadJoint{} under joint selection.
Under survey selection it is $\spreadSurvey$, so the slope of the curve
would carry almost no information about the future path of short rates.

The survey leads us to an investor who enters the sample seeing almost no
prospect of a change of regime. The prior mean probability of leaving the
calm regime in a given quarter falls from \calmExitJoint\% under joint
selection to \calmExitSurvey\%, and the prior mean ratio of innovation
variances falls from \varianceRatio{} to \surveyRatio{}
(Table~\ref{tab:selected_prior}). This investor starts out close to
having a single law in mind. Three of the nine parameters of this prior lie
at the limits of their ranges. In 1980Q4 the expected
ten-year average rises by \surveyMove{} basis points, more than three
times the rise in the yield, and the residual falls by \surveyWedge{}
basis points, whereas it rose by \wedgeTwoMove{} under joint selection.
The revision also exceeds the \oneMove{} basis points of the one-law investor,
whose prior is estimated on both sources of evidence.

Allowing for two regimes does not by itself make the increase of 1980
look temporary. It is the yield-curve statistics that select a prior
with occasional bursts of volatility, and such a prior implies a modest
revision. The two sources
differ in the horizons they cover and also in the episodes they record,
since the ten-year yield is observed from \earliestLong{} and the survey
only from \surveyStart{}.
\subsection{Implications for estimates of term premia}

An economist who estimated beliefs on the survey alone would conclude
that the term premium on ten-year bonds fell by \surveyWedge{} basis points in
the autumn of 1980.
The conclusion would rest on expectations at horizons the survey does not
cover, and it would come from a prior that misses how the yield curve
predicts short rates. Surveys are valuable for measuring expectations over the next year. Using
them to measure variation in long-term premia requires an additional
assumption about how investors extrapolate, and the yield curve contains
information about that assumption.

Our results do not imply that premia are constant. We impose constancy
only to map forecasts into regression slopes, and time variation in the
compensation for interest rate risk is a natural explanation for the
movements in the residual that remain. Professional forecasters and the
marginal investor in the bond market may also hold different beliefs, as
the survey gives each respondent the same weight regardless of the size
of that respondent's bond portfolio. If the joint model failed to fit
both sources, that failure alone could not tell these explanations apart.
\FloatBarrier

\section{Conclusion}\label{sec:conclusion}

Structural models of expectations face a clear computational limit. Estimating
unknown parameters or initial beliefs nests the agents' inference problem inside
an outer search over thousands of candidates. World model econometrics
addresses that limit by learning the agents' belief-updating rule once across
the candidate space while keeping the structural laws of motion exact. Search
takes milliseconds. One trained network serves alternative criteria without
retraining, and independent numerical integration at the selected estimate
keeps approximation error out of the reported results. On the one-law benchmark
where exact quadrature is available, the method selects the prior ranked first
among 120 candidates. In our nine-dimensional two-law extension, it replaces a
\timeDirect{} calculation per candidate with an \timeSearch{} millisecond
evaluation at search precision. Training and search finish in under five hours.

In the application, what investors are allowed to learn about alters the
economic story. We compare two Bayesian investors who observe the same postwar
bill rates and match the same 29 survey and yield-curve moments. Allowing
temporary movements to switch between calm and volatile regimes cuts overall
discrepancy by \totalGain\%. More than half of that gain comes from how
forecasts respond to news.

The difference is sharpest during the Volcker tightening. Almost identical in
1980Q3, the two investors' expected ten-year average short rates split by
\gapFall{} basis points one quarter later. Under one law, expected short rates
jump by nearly twice the rise in the ten-year yield, so the yield residual
drops sharply. Under two laws, expected short rates account for roughly half of
the yield increase, and the residual rises. The learning mechanism emphasized
by FNS operates in both models, yet its reading of an episode depends on the
explanations investors can entertain. A one-law econometrician handed exact
moments generated by the two-law investor still recovers nearly the same
oversized revision found in the data.

These findings carry a practical lesson for measuring term premia. Estimates
should be checked against both the model of learning and the evidence used to
discipline it. Survey forecasts covering one to four quarters do not pin down
ten-year expectations on their own. Re-estimating our two-law prior on the SPF
alone favors beliefs that miss yield-curve predictability badly and imply a
1980Q4 revision in expected ten-year short rates more than three times as large
as the move in the ten-year yield.

Beyond interest rates, world model econometrics makes empirical models
tractable that previously had to be simplified. Postwar inflation, where the
relative importance of permanent and temporary shocks has shifted over time
\citep{stock}, is a natural next setting. Cross-sectional prior heterogeneity
estimated from survey disagreement is another. Within term-structure modeling
itself, our two-law model leaves the near-zero interest rate years unexplained,
pointing toward investors who account explicitly for the effective lower bound
or entertain a wider set of regimes.

\clearpage
\begingroup
\linespread{1.04}\selectfont\small
\setlength{\bibsep}{6pt}
\bibliographystyle{plainnat}
\bibliography{References}
\endgroup
\clearpage
\appendix

\section{Initial beliefs and updating}\label{app:initial}

\subsection{Parameterization}

For the one-law specification let $\sigma^2$ be total innovation
variance and let $\gamma$ be the share attributable to permanent
innovations. Thus $q=\gamma\sigma^2$ and the transitory variance is
$(1-\gamma)\sigma^2$. The prior for the common autoregressive coefficient
$\rho$ is normal truncated to $(-1,1)$. The prior for $\gamma$ is beta,
parameterized by its mode and standard deviation. The prior for
$\sigma^2$ is inverse gamma with shape 1.25 and scale 0.5625.
These distributions are independent at the initial date.

\tabresult{gaussian_prior}{Initial beliefs in the one-law model}
{The location and variance refer to the normal distribution before
truncation. The last two columns describe the distribution of the
permanent share. The final row gives the ranges over which we
re-estimate the prior. Both estimates use the same prior for total
innovation variance.}{}

We retain the FNS family of priors and allow the location of persistence
to vary over the same range as in either regime of the two-law model.
The interval includes the estimate of calm-period persistence.
The one-law estimate nevertheless lies well inside the narrower
interval from 0.50 to 0.95 considered by FNS. The estimated density of the permanent
share is highest at zero. Its mean is \priorShare\%. The investor
therefore allows for permanent shocks even before observing the
postwar rise in rates.

For two laws we use $C$ and $V$ for the calm and volatile regimes.
The definitions of $\gamma$ and $\sigma^2$ now refer to calm periods.
The variance ratio $\kappa=v_V/v_C$ exceeds one. The conditional
variance of the permanent innovation remains $q$ in both regimes.
Each autoregressive coefficient has its own truncated normal prior.
The logarithm of $\kappa-1$ is normal with standard deviation one half
and a mean chosen to deliver the reported prior mean of $\kappa$.

For regime $s$, let $D_s$ denote the reciprocal of the prior mean exit
probability. The stay probability $P_{ss}$ has a beta prior with shape
parameters $20(1-1/D_s)$ and $20/D_s$. Conditional on a given stay
probability, expected duration equals the reciprocal of the exit
probability. Averaging this conditional duration over prior uncertainty
is different from taking the reciprocal of the average exit probability.
We report the latter. The prior factors are independent. In particular,
the investor can learn a relationship between volatility and
persistence without our imposing one on the prior.

\tabresult{selected_prior}{Initial beliefs in the two-law model}
{The last two columns correspond to the estimates in
Table~\ref{tab:survey_selection}. Locations and scales refer to the
normal distributions before truncation. Scales are standard deviations.
The variance ratio compares volatile with calm periods. The last two
rows report the reciprocal of the prior mean probability of leaving
the indicated regime, in quarters.}{}
\FloatBarrier

\subsection{The initial observation}

The starting values deserve attention because the permanent component
is a random walk. Write $y_1$ for the first observed rate. We initialize
the permanent component around $y_1$ with variance one in squared
percentage points and offset its deviation from $y_1$ with the
transitory component. We then apply the first transition. Given
parameters and regime $j$, the variance of the first observation under
this initialization is
\[
 S_j=(1-\rho_j)^2+q+v_j.
\]
The initial forecast error is zero by construction. The associated
normal density factor is $(2\pi S_j)^{-1/2}$. The first filtered
permanent component is centered at $y_1$ and has variance
\[
 \frac{qv_j+v_j+\rho_j^2q}{S_j}.
\]
The initial regime probabilities are proportional to the stationary
probabilities implied by the transition matrix times the density
factor. We retain the same factor in the initial parameter weights.
Centering at the observed rate means this amounts to a tilt in the
prior. It contains no independent news about the level of interest
rates.

The first observation also matters when we condition on a path of the
permanent component to learn about the parameters. The FNS state
calculation includes the first transition. Their parameter calculation
uses transitions between successive recorded states. It thus leaves out
the joint density of the first observation and the first recorded state.
The variance above depends on the parameters even after conditioning
on $y_1$. Omitting this density is therefore different from simply
conditioning on the initial bill rate. We include it in both calculations.

\subsection{From the FNS estimates to the one-law benchmark}\label{app:updating}

The first row of Table~\ref{tab:updating} reproduces all 29 model
coefficients in Tables~3 and~4 of FNS to the precision they report.

The second row keeps the FNS prior and quarterly updating rule fixed.
We use conditional Monte Carlo to reduce simulation error, which
enters the forecast error and the revision in equation~\eqref{eq:revision}
with opposite signs and can distort the slope. For each parameter
draw we integrate out future shocks, then average the forecasts across
\updatingReps{} independent simulations before running the regressions.
The two rows also differ in how we draw the parameters, so the gap
between them cannot be attributed to future shocks alone.\footnote{See
\citet{kruger} for a related comparison of predictive distributions.}

The third row evaluates the published FNS prior under the rule FNS
use to select it \citep[Appendix~D]{fns}. Outside the lower-bound
period, FNS update beliefs about parameters every fourth quarter
during the search, starting in 1961Q3, and every quarter in their
reported results. They update the states quarterly in both cases.

\tabresult{updating}{How the updating rule affects the one-law estimates}
{All rows use unrounded empirical targets. The first uses the
unrounded FNS replication. The numbered changes are cumulative.
Only the last row changes the prior. S.E. is the simulation standard
error of $J$, computed by leaving out one replication at a time.
It excludes uncertainty in the data and in the original FNS run.
In the last two rows, learning continues at the lower bound, so we
can compute forecasts for the entire sample by Kalman filtering and
quadrature without simulation. The last column reports the 1980Q4 revision in the expected ten-year
average bill rate in basis points.}{}

Once we include the initial density, we integrate directly over
parameters until learning resumes after the lower-bound period.
Thereafter we impose the FNS exclusions on transitions conditional
on the path of the two unobserved components.

With updates every fourth quarter, including the initial density
changes the joint loss by \initialDiff{}, with a simulation standard error of
\initialSE{}. Allowing the parameters to respond every quarter
raises the loss from \annualFit{} to \quarterlyFit{}. The survey
statistics come closer to their empirical counterparts, but the
discrepancy on the yield slopes more than doubles.

The last change concerns 2009Q1--2015Q4. When the bill rate is at
or below 0.25\%, FNS continue to filter the states but suspend learning
about parameters. When learning resumes they exclude transitions
with either endpoint in this interval. A constrained rate may reveal
little about the rate the central bank would otherwise have chosen.

Our investor models the observed bill rate. Several years of small
movements should lead an investor who expected large shocks to
reconsider their size and persistence. We therefore use every
observation to learn about both states and parameters. The loss rises
slightly, from \quarterlyFit{} to \allLearningFit{}. At a fixed prior
this change leaves forecasts before 2009 untouched. An explicit
lower bound would give the same observations a different
interpretation (Section~\ref{sec:quiet}).
\FloatBarrier

\section{Computing and checking the forecasts}\label{app:wm}

\subsection{The conditional forecast}

For parameters $\theta$ define $w_{tj}(\theta)$ as the probability of
regime $j$ at date $t$ given the rate history and those parameters.
Let $m_{tj}(\theta)$ denote the conditional mean of the permanent
component given that regime. Define $a_j(h)$ as the expected product
of the next $h$ persistence coefficients starting in $j$, conditional
on the parameters, with $a_j(0)=1$. For a positive
horizon the law of iterated expectations gives
\[
 a_j(h)=\sum_{i=1}^{K}P_{ji}\rho_i a_i(h-1).
\]
Given $\theta$, future innovations to both components have zero
conditional mean. Thus the forecast is
\begin{equation}
 f_t(h)=\int\sum_{j=1}^K w_{tj}(\theta)
 \left[m_{tj}(\theta)+a_j(h)\{y_t-m_{tj}(\theta)\}\right]
 \pi_t^\xi(\theta)\,d\theta.
 \label{eq:conditional}
\end{equation}
In the one-law case the product becomes $\rho^h$. At horizon zero the
expression returns $y_t$ for any prior, and as the horizon increases the
permanent component alone remains. In the notation of
Section~\ref{sec:general}, $B_h(y^t,z_t,\theta)=m_t+a_{s_t}(h)(y_t-m_t)$, and
the term in square brackets is its mean over the permanent component in
regime $j$. For intermediate horizons it is
important to average the product inside the integral. Plugging in
separate posterior means would discard the dependence between beliefs
about persistence and beliefs about the permanent component.

With two laws, the world model supplies the two ingredients of this
expression that have no closed form. $Q$ approximates $\pi_t^\xi(\theta)$, and $F$
approximates $w_{tj}(\theta)$ and the distribution of the permanent
component whose mean is $m_{tj}(\theta)$.

\subsection{The training objective}

We describe the two-law case. Write $y^t$ for the rate history through
quarter $t$, $Q_\phi(\theta\mid y^t,\xi)$ for the density of the
parameters and $F_\psi(s_t,m_t\mid y^t,\theta)$ for the joint
distribution of the current regime and permanent component, where $\phi$
and $\psi$ collect the weights of the two networks.

\paragraph{Simulated histories.}
We draw a prior $\xi$, parameters $\theta$ from that prior, a history of
regimes, permanent components and bill rates from
equations~\eqref{eq:level} to~\eqref{eq:transitory}, and a date $t$. The
first term of the objective is
\begin{equation}
 \mathcal L_{\mathrm{sim}}(\phi,\psi)=
 -\mathrm{E}\big[\log Q_\phi(\theta\mid y^t,\xi)
 +\log F_\psi(s_t,m_t\mid y^t,\theta)\big].
 \label{eq:simloss}
\end{equation}
The expected log score is maximized by the true conditional
distributions. With sufficiently flexible networks, the minimizer of
$\mathcal L_{\mathrm{sim}}$ is therefore the investor's posterior for
every prior covered in training. We spread half of the priors over the
ranges in Table~\ref{tab:selected_prior}. For the other half we draw the
reciprocal mean exit probabilities between 4 and 150 quarters, so that
changes of regime occur frequently.

\paragraph{The observed history.}
For a date $t$ and a prior $\xi$, we draw parameter vectors
$\theta_1,\dots,\theta_N$ from a proposal density $r$ that mixes the
current $Q$, a wider version of it and the prior. For each $\theta_i$ we
draw regime sequences $s_{i1},\dots,s_{iM}$ from an auxiliary network, the
smoother, with probabilities $g(s\mid y^t,\theta_i)$. Conditional on a
sequence, the permanent component is normal and the Kalman filter gives
the joint density $p(y^t,s\mid\theta_i)$. Define
\begin{equation}
 \ell_{ik}=\frac{p(y^t,s_{ik}\mid\theta_i)}{g(s_{ik}\mid y^t,\theta_i)},
 \qquad
 \omega_i\propto\frac{\pi_\xi(\theta_i)}{r(\theta_i)}\,
 \frac1M\sum_{k=1}^M\ell_{ik},
 \qquad
 \omega_{ik}=\frac{\ell_{ik}}{\sum_{k'}\ell_{ik'}},
 \label{eq:trainweights}
\end{equation}
with the $\omega_i$ normalized to sum to one. The average of $\ell_{ik}$
over sequences is an unbiased estimate of the likelihood $L_t(\theta_i)$,
so the weighted draws approximate the posterior in
equation~\eqref{eq:bayes} as $N$ grows. The second term of the objective
is
\begin{equation}
 \mathcal L_{\mathrm{US}}(\phi,\psi)=
 -\mathrm{E}\sum_{i=1}^N\omega_i\Big[\log Q_\phi(\theta_i\mid y^t,\xi)
 +\sum_{k=1}^M\omega_{ik}\,\mathrm{E}_{ik}\log
 F_\psi(s_t,m_t\mid y^t,\theta_i)\Big],
 \label{eq:usloss}
\end{equation}
where the outer expectation is over dates and priors and
$\mathrm{E}_{ik}$ is taken over the current state given $\theta_i$ and
sequence $s_{ik}$. We use $N=128$ and $M=64$. We minimize
$\mathcal L_{\mathrm{sim}}+\tau\mathcal L_{\mathrm{US}}$, with the
weight $\tau$ set separately for $Q$ and $F$ to keep the gradients of
the two terms in proportion. Additional terms score the forecast curve
over forty quarters and, on simulated histories, the density of next
quarter's bill rate. We give less weight to examples in which a few draws
carry most of the weight. No step of the training uses
a numerical solution of the investor's problem on the US history.

\paragraph{Dates and priors.}
Each batch from the observed history uses one date and four priors. Two
of the priors are among those that fit the survey and yield regressions
best according to the current world model, one is among those for which
the weights in equation~\eqref{eq:trainweights} are most uneven, and one
is drawn at random. We update the lists of well-fitting and difficult
priors five times during training. We draw 40\% of the dates uniformly. The others favor dates at
which the yield regressions are most sensitive to the forecasts and the
weights are uneven.

\paragraph{The form of the two parts.}
Each part has its own summary of the rate history, produced by a network
that reads recent changes, deviations from trailing averages and measures
of recent volatility over several windows. A summary for quarter $t$ uses
observations only through $t$. In the final stage of training we hold the
summaries fixed and give $Q$ the form used in panel B of
Figure~\ref{fig:world_model}. For the two persistence coefficients, the
permanent share, the variance ratio and the two stay probabilities, we
represent the likelihood by a mixture of 64 components, each a product of
normal and beta factors. We use the logarithm of the excess variance
ratio over one. Each factor can be multiplied by the prior and normalized
analytically. Let $\vartheta_1,\dots,\vartheta_6$ denote these six parameters and
$\zeta_t$ the summary of the rate history. The approximate likelihood is
\begin{equation}
 \tilde{L}(\vartheta\mid y^t;\xi)=\sum_{c=1}^{64}\alpha_c(\zeta_t,\xi)
 \prod_{r=1}^{6}k_r\big(\vartheta_r;\nu_{cr}(\zeta_t,\xi)\big),
 \label{eq:conjugate_mix}
\end{equation}
where the weights $\alpha_c$ are nonnegative and sum to one, the networks
supply $\alpha_c$ and $\nu_{cr}$, and each kernel $k_r$ is normal or beta to
match the marginal prior $\pi_{\xi r}$ of its parameter. Multiplying
equation~\eqref{eq:conjugate_mix} by $\prod_{r=1}^{6}\pi_{\xi r}(\vartheta_r)$
yields a 64-component mixture in the same family whose posterior component
weights are proportional to $\alpha_c(\zeta_t,\xi)\prod_{r=1}^{6}Z_{cr}(\zeta_t,\xi)$,
with closed-form marginal normalization constants
\begin{equation}
 Z_{cr}(\zeta_t,\xi)=\int k_r\big(u;\nu_{cr}(\zeta_t,\xi)\big)\,\pi_{\xi r}(u)\,du.
 \label{eq:conj_norm}
\end{equation}
This removes numerical integration from Bayes' rule for the prior weights,
though we still draw parameter vectors from the resulting mixture posterior to
evaluate the forecast integral~\eqref{eq:conditional} by Monte Carlo
(\searchDraws{} draws per date during the search and two independent sets of
\finalDraws{} for each finalist). We estimate the conditional distribution of
the remaining variance parameter separately. The world model used in the search
has about 1.65 million weights.

\subsection{Summary of the procedure}

The estimation proceeds in five steps. Steps 1 to 3 below make up step~2 of
Section~\ref{sec:steps}, and steps 4 and 5 correspond to its steps~3 and~4.
\begin{enumerate}
\setlength{\itemsep}{2pt}
\item Train the smoother on simulated histories, for which the regimes
are known.
\item Train $Q$ and $F$ on simulated histories, and then on simulated and
US histories together.
\item Hold the summaries of the rate history fixed, complete the training
of $F$ and estimate the final form of $Q$, in which the prior enters
analytically. Discard the smoother.
\item Search over priors with the world model. Screen a broad set of
priors, refine the search around 24 promising starting points and
compare 40 finalists. For each finalist, average the forecast curves from
two independent sets of 16,384 draws per date before computing the loss.
\item Hold the selected prior fixed and compute the investor's beliefs by
numerical integration.
\end{enumerate}
Steps 1 to 3 are carried out once. For the survey-only exercise in
Section~\ref{sec:selection} we repeat steps 4 and 5 and drop the yield
regressions from the ranking. Step 5 uses a different method and fresh
draws, which we describe next.

\subsection{Accuracy on the US rate history}\label{app:numeric}

\paragraph{Restrictions for every prior.}
Regime probabilities are nonnegative and sum to one, and the permanent
and temporary components add up to the observed bill rate. Both
properties hold by construction. Since the summary for a given quarter
uses only the rates observed through that quarter, changing later
observations should leave the forecast unchanged. If we impose identical
laws in both regimes, we should recover the one-law forecast. This last
check requires imposing equality outside the range of variance ratios
used in estimation.

\paragraph{One law.}
We compare forecasts from the one-law world model with those obtained
by Kalman filtering and numerical integration. We use the same US rates
at each of the \gaussFinalists{} finalists and at \gaussPanel{}
additional priors. For this validation the world model was trained
and asked to choose over a subset of the ranges in
Table~\ref{tab:gaussian_prior}. The location of persistence ranges
from 0.50 to 0.95. The lower limits for its variance, the mode of
the permanent share and the standard deviation of that share are
0.0001, 0.001 and 0.005, respectively. The other upper limits are
unchanged. The comparison with the direct estimate uses the wider
ranges in the table. For each prior we compute the discrepancies over
dates and horizons before taking the largest value across priors.

\tabresult{gaussian_accuracy}{Accuracy of the one-law world model}
{The first four rows give root mean squared differences from the
numerical calculation. A revision compares forecasts made one quarter
apart for the same future date. The last row gives the 95th percentile
of absolute forecast differences across dates and horizons. Each row
reports the largest value of its statistic across priors. All entries
are in basis points.}{}

\paragraph{Two laws.}
Here we assess the precision of the numerical calculation itself,
holding each of the two priors in Table~\ref{tab:survey_selection}
fixed in turn.
For a fixed parameter vector we propagate the joint density of the
permanent component and current regime. Knowing the bill rate makes
the transitory component the difference between that rate and the
permanent component. We integrate over the previous state and apply
the regime transition probabilities, incorporate the new observation
and normalize. The normalization factors give the likelihood of each
successive observation. This calculation is independent of the learned
state probabilities.

For the jointly selected prior we use preliminary draws to locate
regions of high posterior probability. Applying the same procedure
to the SPF selection gave a minimum effective sample size of
\trialEss{} and a median forecast gap of \trialGap{} basis points.
Both failed the requirements in Table~\ref{tab:integration}. We kept
the SPF prior fixed and used sequential Monte Carlo to construct a
proposal distribution. As each observation arrives we update the
weights on the parameter draws. When the weights become concentrated,
we resample and move the draws to explore regions of high posterior
probability. We use these draws only to fit the proposal distribution.

For each prior we hold the fitted distribution fixed and draw two
fresh, independently randomized samples of \bankSize{} parameter
vectors each. At each date we weight a parameter vector by its prior
density times the likelihood of rates observed to date, divided by its
proposal density. The mean weight estimates the evidence, the density
of the observed rate history under the prior. We combine the two
forecast estimates at each date in proportion to these estimates of
the evidence. We then run the regressions on the pooled forecasts.

\tabresult{integration}{Precision of numerical integration at the two selected priors}
{Effective sample size is the reciprocal of the sum of squared normalized
weights. We take the minimum over both samples and all dates starting one
quarter before the first scored forecast. The relative loss difference
is the absolute difference divided by the mean of the two losses. We use
$J$ for joint selection and $J_S$ for SPF selection. We compute the root
mean squared forecast gap across forty horizons at each date and report
the median over dates. Log evidence is compared at the last date.}{}
\FloatBarrier

Both calculations meet all five requirements. For the SPF selection
the two samples imply increases of \surveyMoveA{} and \surveyMoveB{}
basis points in the expected ten-year average in 1980Q4. The samples
share a fitted distribution. They can agree even if both miss a region
of high posterior probability.
The checks address sampling precision conditional on the integration
method. They leave open uncertainty about the empirical moments and
the specification of beliefs.

\ifnum\matchedHistory=1
For the jointly selected prior we also refined the state grid for
selected parameter draws. These include draws at dates of low effective sample
size and at the date of largest forecast disagreement. The largest
absolute change along a forecast path in these checks was
\gridBp{} basis points. This is a local sensitivity check. Refining
a subset of draws places no uniform bound on the integration error.
\fi

\FloatBarrier
\clearpage
\section{Survey and yield-curve estimates}\label{app:all}
\tabresult{moments}{The full set of targeted statistics}
{Quarters indicate forecast horizons in the first four groups and
maturities in the last two. Errors are realizations less forecasts in
annual percentage points. All regressions include an intercept. The lag
equals the forecast horizon. Each row uses common dates across columns.}
{}
\FloatBarrier

\clearpage
\section{Historical estimates}\label{app:dates}
\tabresult{dates}{Interest rates and beliefs at selected dates}
{Bill is the observed three-month rate. Trend is the filtered permanent
component. Avg. is the expected average short rate over forty quarters.
Columns 1 and 2 correspond to the one- and two-law models. The final
column gives the two-law filtered probability of the volatile regime.
Rates and probabilities are in percent.}{}
\tabresult{volatile_spells}{Spells in which the volatile regime is more likely}
{Each spell consists of consecutive quarters with a filtered probability
strictly above one half. Means cover quarters in the indicated spell.
The final mean weights all classified quarters equally. These are
assessments conditional on the prior and the information available at
the time.}{}
\FloatBarrier

\end{document}

%% file: tables/numbers.tex
\newcommand{\billStart}{9.15}
\newcommand{\billEnd}{13.61}
\newcommand{\billMove}{446}

\newcommand{\bondMove}{124}

\newcommand{\oneEnd}{10.77}
\newcommand{\oneMove}{243}

\newcommand{\twoEnd}{8.92}
\newcommand{\twoMove}{59}

\newcommand{\levelOneMove}{217}

\newcommand{\levelTwoMove}{3}

\newcommand{\wedgeOneMove}{119}

\newcommand{\wedgeTwoMove}{66}
\newcommand{\annualMove}{239}
\newcommand{\quarterlyMove}{266}
\newcommand{\annualFit}{0.01898}
\newcommand{\quarterlyFit}{0.02808}
\newcommand{\initialDiff}{0.00006}
\newcommand{\initialSE}{0.00023}
\newcommand{\updatingReps}{16}
\newcommand{\gapFall}{185}
\newcommand{\gapSurvey}{19}
\newcommand{\gapBeyond}{166}
\newcommand{\gapLater}{33}
\newcommand{\billPeak}{15.05}
\newcommand{\probPeak}{11.4}
\newcommand{\probEarly}{80.2}

\newcommand{\probVol}{98.6}
\newcommand{\priorShare}{5.84}
\newcommand{\oneFit}{0.020660}
\newcommand{\twoFit}{0.005205}
\newcommand{\wmFit}{0.005071}
\newcommand{\baseFit}{0.028417}
\newcommand{\allLearningFit}{0.02842}
\newcommand{\surveyCutoff}{0.768}
\newcommand{\totalGain}{74.8}
\newcommand{\surveyGain}{69.1}
\newcommand{\slopeGain}{82.8}
\newcommand{\revisionGain}{56.1}
\newcommand{\otherGain}{58.1}
\newcommand{\revisionData}{0.339}
\newcommand{\revisionOne}{0.624}

\newcommand{\longSlopeData}{-2.752}

\newcommand{\longSlopeTwo}{-2.726}
\newcommand{\biasData}{-0.704}
\newcommand{\biasOne}{-0.564}
\newcommand{\biasTwo}{-0.507}
\newcommand{\volQuarters}{52}

\newcommand{\lastVol}{1983Q1}
\newcommand{\tenError}{3.04}
\newcommand{\forecastError}{3.34}
\newcommand{\eventError}{1.4}
\newcommand{\numGap}{0.192}
\newcommand{\bankSize}{131,072}
\newcommand{\bankRiseA}{58.44}
\newcommand{\bankRiseB}{58.65}
\newcommand{\peakActual}{203.89}
\newcommand{\quietActual}{2.15}
\newcommand{\peakShare}{52.7}
\newcommand{\peakPeriod}{1979Q1--1982Q4}
\newcommand{\quietPeriod}{2011Q4--2015Q3}
\newcommand{\varianceRatio}{40.0}
\newcommand{\calmRho}{0.96}
\newcommand{\volatileRho}{0.58}
\newcommand{\eventRank}{1}
\newcommand{\minorGap}{26.5}
\newcommand{\earlyGap}{38}
\newcommand{\laterLevel}{100}
\newcommand{\finalOne}{1.67}
\newcommand{\finalTwo}{2.34}
\newcommand{\peakTrendGap}{264}
\newcommand{\peakAvgGap}{54}

\newcommand{\surveyStart}{1981Q3}
\newcommand{\earliestLong}{1971Q3}
\newcommand{\gaussRms}{0.45}
\newcommand{\gaussSelected}{0.020707}
\newcommand{\gaussExcess}{0.23}
\newcommand{\gaussFinalists}{24}
\newcommand{\gaussPanel}{96}
\newcommand{\refitMove}{242}
\newcommand{\refitStartGap}{0.52}
\newcommand{\refitTrendMove}{216}
\newcommand{\refitDataGap}{1.84}
\newcommand{\refitInvestorGap}{41.58}
\newcommand{\refitLoss}{0.017505}
\newcommand{\refitDates}{234}
\newcommand{\simCount}{20,000}

\newcommand{\peakFraction}{9.0}
\newcommand{\quietCount}{0}
\newcommand{\quietSim}{38.6}
\newcommand{\repeatLoss}{0.005171}
\newcommand{\repeatRise}{61}
\newcommand{\repeatCorr}{0.991}
\newcommand{\repeatCount}{42}
\newcommand{\matchedHistory}{1}
\newcommand{\gridBp}{0.00059}
\newcommand{\trialEss}{51}
\newcommand{\trialGap}{1.67}
\newcommand{\directCalls}{2,155}
\newcommand{\gaussianCalls}{6,597}
\newcommand{\switchingCalls}{41,918}
\newcommand{\switchingFinalists}{40}
\newcommand{\timeDirect}{20~min 32~s}
\newcommand{\timeSearch}{82}

\newcommand{\timeRepeats}{11}
\newcommand{\timeWorkers}{18}
\newcommand{\searchDraws}{4,096}
\newcommand{\finalDraws}{16,384}
\newcommand{\spreadData}{0.706}
\newcommand{\spreadJoint}{0.636}
\newcommand{\spreadSurvey}{-0.052}
\newcommand{\surveyRatio}{1.34}
\newcommand{\calmExitJoint}{1.28}
\newcommand{\calmExitSurvey}{0.01}
\newcommand{\surveyMove}{390}
\newcommand{\surveyWedge}{266}
\newcommand{\surveyMoveA}{390.31}
\newcommand{\surveyMoveB}{390.37}
\newcommand{\surveyDrop}{87.8}
\newcommand{\slopeMultiple}{149}